\documentclass[a4paper,fleqn]{cas-sc}

\usepackage[numbers,sort&compress]{natbib}
\usepackage{graphicx}
\usepackage{nicefrac}
\usepackage{subcaption}
\usepackage{epstopdf}
\usepackage{hyperref, soul}
\usepackage[ruled,linesnumbered,noend]{algorithm2e}
\DontPrintSemicolon
\usepackage[nameinlink]{cleveref}
\crefname{algocf}{Algorithm}{Algorithms}
\crefname{algocfline}{line}{lines}
\usepackage{siunitx}
\usepackage{setspace}
\usepackage{booktabs}
\usepackage{multirow}
\usepackage{amsmath}
\usepackage{bm}
\usepackage{placeins}
\usepackage{xfrac}
\usepackage[dvipsnames,x11names]{xcolor}

\hypersetup{
	colorlinks = true,
	urlcolor   = blue,
	citecolor  = blue,
}

\providecommand{\doi}[1]{\url{https://doi.org/#1}}

\newcommand{\scrP}{\text{\usefont{U}{rsfs}{m}{n}P}}
\begin{document}
\let\WriteBookmarks\relax

\shorttitle{Linear-implicit timestepping for bodies in motion}

\shortauthors{H. Dunn et al.}

\title[mode=title]{Linear-implicit timestepping for bodies in motion with
spectral/hp element methods}

\author[1]{Harry Dunn}[orcid=0009-0007-0341-3571]

\ead{h.dunn1@newcastle.ac.uk}

\credit{}

\author[2]{Henrik W\"ustenberg}[orcid=0009-0008-3640-5399]

\ead{h.wustenberg@imperial.ac.uk}

\credit{}

\author[1]{Mohsen Lahooti}[orcid=0000-0002-9659-7344]

\cormark[1]

\ead{mohsen.lahooti@newcastle.ac.uk}

\credit{}

\affiliation[1]{organization={School of Engineering, Newcastle University},
            city={Newcastle upon Tyne},
            postcode={NE1 7RU},
            country={United Kingdom}}

\affiliation[2]{organization={Department of Aeronautics, Imperial College London},
            addressline={South Kensington Campus},
            city={London},
            postcode={SW7 2AZ},
            country={United Kingdom}}

\cortext[1]{Corresponding author}

\begin{abstract}
Scale-resolving simulations of flows involving moving bodies are computationally expensive, especially at industrial scales and over long periods of time due to the timestep restrictions imposed by the CFL condition. To reduce these costs, we present a high-order linear-implicit method using the moving reference frame (MRF) formulation of the Navier--Stokes equations. The equations are discretised using high-order spectral/hp element methods and implemented in the open-source Nektar\texttt{++} framework. 
The linear-implicit approach linearises the implicit time-discretisation of the advection term, thus allowing the advection term to be treated implicitly and a large timestep size to be used without coupling the velocity components.
Additionally, a compatible high-order outflow boundary condition is implemented for the MRF method. 
Together, these reduce the computational cost of such scale-resolved simulations through the increased allowable timestep. The presented method has been rigorously tested with benchmark problems. The tests comprised cases with
translation, rotation or both, in two and three dimensions, at Reynolds numbers
from $\mathcal{O}(10)$ to $\mathcal{O}(10^{4})$. Throughout the tests, the implicit
scheme's stability was a major improvement over the explicit scheme, allowing
timesteps to be increased by at least an order of magnitude whilst capturing solutions accurately. The increase in timestep allows solutions to be obtained about $10$ to $14$ times faster for translating bodies and $5$ to $13$ times faster for those involving rotation on the same computing system, representing a substantial decrease in computational cost and a significant step towards scale-resolved
simulations of flows over moving geometries at industrial scales.

\end{abstract}

\maketitle

\section{Introduction}\label{sec:intro}

Flows involving moving geometries are commonplace in industrial applications
such as wind and tidal turbines, turbomachinery and rotorcraft. Numerical
simulations of such flows are challenging, as the motion of the body requires an
efficient numerical approach to handle the moving geometry. The demand for high
accuracy poses a further challenge, requiring high-fidelity approaches such as
large-eddy simulation (LES) or direct numerical simulation (DNS), which are
computationally expensive due to their resolution requirements, even for
stationary geometries. In these approaches, the advection term of the
Navier--Stokes equations is often treated explicitly, which restricts the
timestep size. The need for extended simulations to cover a
physical flow time spanning several motion periods only exacerbates the
situation. To address these challenges, in this work, we present a linear-implicit moving-reference-frame (MRF)
formulation for high-order spectral/hp element methods that offers a robust numerical framework for high-fidelity simulation of flows with moving geometries over long flow times.

There are a variety of approaches available for simulation of problems with
moving geometries. One of the most commonly used methods to capture the embedded
interfaces in fluid flows that include the moving/deforming solid interfaces is
the well-known arbitrary Lagrangian--Eulerian (ALE) method
\citep{hirtArbitraryLagrangianeulerianComputing1974,doneaArbitraryLagrangianeulerianFinite1982,Donea2004Aribtrary}.
However, for large movement of the object, the fluid elements could become
severely distorted and thus require re-meshing, which can be computationally
expensive \citep{wang2012semi}. Additionally, transferring the solution from the
old distorted mesh to the new one can reduce the accuracy \citep{wang2012semi}.
Other approaches such as sliding meshes
\citep{ferrerHighOrderDiscontinuous2012,ramirezNewHighresolutionpreservingSliding2015,laughton2021comparison,
lahootiDiscontinuousGalerkinSimulation2025} and overset grids
\citep{Chan2009overset} can be used to interface between the moving and
stationary regions within the domain. In both cases, the interface between the
regions relies on interpolation, which may degrade the accuracy, especially for
high-order schemes
\citep{ramirezNewHighresolutionpreservingSliding2015,laughton2021comparison}.
Immersed boundary (IB) methods
\citep{peskinImmersedBoundaryMethod2002,mittalImmersedBoundaryMethods2005,verzicco2023Immersed}
are another class of method for simulation of moving bodies in flows, in which a
body-conforming mesh is avoided altogether. Despite the versatility of IB
methods, the treatment of the interface often leads to a lower order of accuracy
than the underlying method at the interface location. Additionally, proper
treatment of the embedded interface for high-Reynolds-number flows remains an
open challenge and the main limitation of this class of methods
\citep{huang2019immersed,verzicco2023Immersed}.

An alternative to these methods is the MRF approach
\citep{gledhillTheoreticalTreatmentFluid2016, lahootiDNSFluidstructureInteraction2023}, in which the governing equations
are solved in a frame of reference attached to the moving body. The effects of
the body's translation and rotation then appear as additional terms in the
Navier--Stokes equations, so that a body-conforming mesh can be used throughout
the simulation without re-meshing or interpolation between mesh regions. This
approach has been implemented in the spectral/hp element framework
Nektar\texttt{++}
\citep{cantwell2015nektarpp,moxeyNektarEnhancingCapability2020} and used for
fluid--structure interaction \citep{lahootiDNSFluidstructureInteraction2023},
plunging aerofoils and wings
\citep{sonLeadingedgeVortexDynamics2022,gaoThreedimensionalTransitionForce2023}
and vertical-axis wind turbines \citep{dunnVAWTNearWake2026}. However, the
current implementation uses an explicit time discretisation for the advection
term and is thus subject to the timestep size restriction imposed by
the Courant--Friedrichs--Lewy (CFL) condition. This poses limitations and difficulties in utilising the method for long-run high-fidelity simulations and industrially relevant applications. 

In parallel, regardless of how the moving geometry is handled, the method should accurately
predict turbulent transition, flow separation and vortex interactions, all
commonplace in industrial flows. Reynolds-averaged Navier--Stokes (RANS)
simulations are the most common prediction approach in engineering design due to
their relatively low computational cost. However, they struggle with
laminar-to-turbulent transition
\citep{mayle1991IGTIScholar1991,langtryCorrelationBasedTransitionModeling2009}
and large separation
\citep{spalartCommentsFeasibilityWings1997,spalartStrategiesTurbulenceModelling2000},
and may not be suitable for simulation of anisotropic turbulent flows as their
model parameters are based on canonical flows
\citep{launderNumericalComputationTurbulent1974,
popeMoreGeneralEffectiveviscosity1975}. Scale-resolving approaches such as DNS
and LES are therefore preferred when the capture of these flow features is
critical. Of course, the main hindrance to these scale-resolving approaches is
that the less the solution relies on modelling, the more spatial degrees of
freedom (DOFs) it requires. Beyond this spatial cost, these flows are typically
simulated for extended times to reach the desired physical time as well as to
obtain converged flow statistics, so the total computational cost depends
strongly on the maximum timestep as well as on the number of spatial DOFs. Aside
from the CFL restriction on the timestep size, the Kolmogorov timescale could
impose a further restriction on the timestep size for resolved simulations
\citep{xiuSemiLagrangianHighOrderMethod2001}. However, for industrial-scale
applications, which are often characterised by high-Reynolds-number flows, the
flow is not often resolved to the Kolmogorov timescale, and the CFL condition
remains the main restriction. Thus, relaxing the timestep restriction imposed by
the explicit treatment of the advection term could considerably reduce the
computational cost of such high-fidelity simulations for moving geometries especially for industrially relevant applications.

Perhaps the most obvious approach to relaxing the CFL restriction is to treat
the advection terms fully implicitly. However, this leads to a fully coupled
system of nonlinear equations, which could be computationally expensive for
resolved simulations. Handling the full nonlinear system is memory demanding,
and solving it requires a nonlinear iterative solver, such as a Newton-type
method. A linear-implicit approach avoids this cost while still relaxing the
timestep restriction. It uses extrapolation to linearise the advection terms in
the Navier--Stokes equations, thus requiring no nonlinear system to solve and keeps the velocity components decoupled, as in the explicit approach. We should note that the velocity--pressure coupling must still be handled to ensure the divergence-free
condition in incompressible flow simulations. Of the available approaches, a
suitable choice for high-order spectral/hp element methods
\citep{karniadakisSpectralHpElement2005} is the high-order velocity-correction
splitting scheme (VCS) of \citet{karniadakisHighorderSplittingMethods1991}.
\citet{simoUnconditionalStabilityLongterm1994} and
\citet{guermondVelocitycorrectionProjectionMethods2003} configured splitting
schemes to use linear-implicit advection terms. This method was implemented and
tested on 2D steady and unsteady flows (without moving geometries) by
\citet{dongUnconditionallyStableRotational2010}, and later within the
Nektar\texttt{++} framework by
\citet{wustenbergImplicitTimesteppingScaleresolved2025} for stationary bodies, where it gives
solutions to high-Reynolds-number flows over industrial geometries about $15$ times
faster than the explicit advection solver
\citep{liosiComparingImplicitTimestepping2026}. In this work, we take the
method a step further and develop a linear-implicit MRF algorithm for
high-order spectral/hp element methods, which relaxes the CFL restriction of
the current explicit MRF formulation and thus enables long-run high-fidelity
simulations of flows with moving geometries in industrially relevant
applications. We have implemented the method in Nektar\texttt{++} and tested
its performance and accuracy on various problems, as presented in the results
section.

The rest of the paper is organised as follows. \Cref{sec:methodology} formulates
the linear-implicit velocity-correction scheme in a moving reference frame, its boundary conditions and solution algorithm. \Cref{sec:results} assesses the
accuracy and performance of the scheme and the timestep increase it permits across a wide variety
of cases including translating, accelerating and rotating frames, and finally, \cref{sec:conclusions} concludes the work and presents its future direction.

\section{Numerical methodology} \label{sec:methodology}

\subsection{Governing equations in a moving reference frame}
\label{sec:meth:mrf}

The governing equations are the incompressible Navier--Stokes equations (NS) within
the moving reference frame (MRF) formulation
\citep{gledhillTheoreticalTreatmentFluid2016,lahootiDNSFluidstructureInteraction2023},
as seen in \cref{eq:ns-mrf},

\begin{subequations}
	\label{eq:ns-mrf}
	\begin{align}
		\frac{\partial\mathbf{u}}{\partial t}
		+ \big(\mathbf{u} - \mathbf{u}_0 - \boldsymbol{\Omega}_0\times\mathbf{x}\big)\cdot\nabla\mathbf{u}
		+ \boldsymbol{\Omega}_0\times\mathbf{u}
		&= -\nabla p + \nu\nabla^{2}\mathbf{u} + \mathbf{f},
		\label{eq:ns-mrf-mom} \\
		\nabla\cdot\mathbf{u} &= 0,
		\label{eq:ns-mrf-cont} \\
		\mathbf{u}|_{\Gamma_{D}} &= \mathbf{w}_{D},
		\label{eq:ns-mrf-bcd} \\
		\left.\frac{\partial\mathbf{u}}{\partial n}\right|_{\Gamma_{N}} &= \mathbf{w}_{N},
		\label{eq:ns-mrf-bcn} \\
		\left.\left(\frac{\partial\mathbf{u}}{\partial n} + \alpha\mathbf{u}\right)\right|_{\Gamma_{R}} &= \mathbf{w}_{R}.
		\label{eq:ns-mrf-bcr}
	\end{align}
\end{subequations}
where $\mathbf{u}=(u,v,w)$ and $\mathbf{x}=(x,y,z)$ are the absolute flow velocity and the local position vector in the MRF coordinates respectively, $p$ is the pressure, $\nu$ is the kinematic viscosity, $\mathbf{f}$ is the forcing term, and $\mathbf{u}_0$ and $\boldsymbol{\Omega}_0$ are the frame's linear and angular velocities respectively. Note that since \cref{eq:ns-mrf} uses the absolute velocity, the MRF formulation has only two additional terms in comparison to the NS
equations in a stationary frame: an advection correction term
$-\big(\mathbf{u}_0 + \boldsymbol{\Omega}_0\times\mathbf{x}\big)\cdot\nabla\mathbf{u}$
and a rotational pseudoforce term $\boldsymbol{\Omega}_0\times\mathbf{u}$. Finally, \cref{eq:ns-mrf-bcd}, \cref{eq:ns-mrf-bcn} and \cref{eq:ns-mrf-bcr} are the Dirichlet, Neumann and Robin boundary conditions on the boundaries $\Gamma_D$, $\Gamma_N$ and $\Gamma_R$ with prescribed values $\mathbf{w}_D$, $\mathbf{w}_N$ and $\mathbf{w}_R$, respectively, with $\alpha$ weighting the Dirichlet and Neumann contributions for Robin-type boundaries. 

\subsection{High-order Velocity Correction Scheme}
\label{sec:meth:vcs}
This section presents the MRF formulation for the NS equations (\cref{eq:ns-mrf})
within the high-order velocity-correction scheme (VCS), which decouples the velocity components from the pressure. The MRF formulation is developed within the spectral/hp element method and implemented within the Nektar\texttt{++} framework, which uses the high-order VCS
\citep{karniadakisHighorderSplittingMethods1991, karniadakisSpectralHpElement2005}. The present method extends our linear-implicit scheme for flows with stationary bodies \citep{wustenbergImplicitTimesteppingScaleresolved2025} to the MRF formulation for moving bodies. Therefore, the main difference between the stationary and MRF formulations arises from the additional terms due to the MRF formulation. Here we first briefly summarise the VCS algorithm with the MRF terms included and in \cref{sec:meth:advection} discuss the treatment of advection terms and the pseudoforce term of the MRF formulation.

We start with the temporal discretisation, which is approximated by a $J$th-order backward differentiation formula (BDF)
in \cref{eq:bdf} \citep{karniadakisHighorderSplittingMethods1991},

\begin{equation}
	\frac{\partial\mathbf{u}}{\partial t} \approx \frac{1}{\Delta t}\left(\gamma\mathbf{u}^{n+1} - \widehat{\mathbf{u}}\right),
	\qquad
	\widehat{\mathbf{u}} = \sum_{q=0}^{J-1}\alpha_{q}\mathbf{u}^{n-q}
	= \begin{cases}
		\mathbf{u}^{n},
		& \gamma = 1, \quad \text{if } J = 1,\\[0.3em]
		2\mathbf{u}^{n} - \tfrac{1}{2}\mathbf{u}^{n-1},
		& \gamma = \tfrac{3}{2}, \quad \text{if } J = 2,
	\end{cases}
	\label{eq:bdf}
\end{equation}
where the order $J$ sets the factor $\gamma$ and the coefficients $\alpha_{q}$.
After substituting \cref{eq:bdf} into \cref{eq:ns-mrf-mom}, the resulting semi-discrete momentum equation is split into a pressure and a velocity sub-step through an intermediate velocity $\widetilde{\mathbf{u}}$, as:

\begin{subequations}
	\label{eq:split}
	\begin{gather}
		\frac{1}{\Delta t}\left(\gamma\widetilde{\mathbf{u}} - \widehat{\mathbf{u}}\right)
		+ \nabla p^{n+1}
		+ \big(\mathbf{u}^{n+1}-\mathbf{u}_0^{n+1}-\boldsymbol{\Omega}_0^{n+1}\times\mathbf{x}\big)\cdot\nabla\mathbf{u}^{n+1}
		+ \boldsymbol{\Omega}_0^{n+1}\times\mathbf{u}^{n+1}
		+ \nu\nabla\times\nabla\times\mathbf{u}^{n+1}
		= \mathbf{f}^{n+1},
		\label{eq:split-pressure} \\[0.4em]
		\frac{\gamma}{\Delta t}\left(\mathbf{u}^{n+1} - \widetilde{\mathbf{u}}\right)
		- \nu\nabla^{2}\mathbf{u}^{n+1}
		- \nu\nabla\times\nabla\times\mathbf{u}^{n+1}
		= 0,
		\label{eq:split-velocity} \\[0.4em]
		\nabla\cdot\widetilde{\mathbf{u}} = 0,
		\label{eq:split-div} \\[0.4em]
		\mathbf{n}\cdot\widetilde{\mathbf{u}}|_{\Gamma_{D}} = \mathbf{n}\cdot\mathbf{w}_{D}^{n+1}.
		\label{eq:split-bc}
	\end{gather}
\end{subequations}

Here, $\widetilde{\mathbf{u}}$ satisfies the divergence-free condition, \cref{eq:split-div}, and the
normal component of the Dirichlet boundary conditions, \cref{eq:split-bc}, where $\mathbf{n}$ is the outward unit normal to the boundary. Additionally,
\citet{orszagBoundaryConditionsIncompressible1986} and
\citet{karniadakisHighorderSplittingMethods1991} showed that second-order or higher temporal accuracy
is possible with a pressure boundary condition that utilises the diffusion operator in rotational form, which is
$-\nu\nabla\times\nabla\times\mathbf{u}$ for incompressible flows. This term is added to and subtracted from
\cref{eq:split-pressure,eq:split-velocity}, respectively, for consistency. The pressure is then updated by
handling the advection, pseudoforce and diffusion terms in \cref{eq:split-pressure} explicitly, with the pressure
equation shown in \cref{eq:pressure-strong}, along with the high-order boundary condition
\citep{karniadakisHighorderSplittingMethods1991} in \cref{eq:pressure-neumann} and the extrapolation
procedure for the explicit terms shown in \cref{eq:extrapolation}, where $^{\star}$ indicates the term
has been extrapolated.

\begin{subequations}
	\label{eq:pressure-substep}
	\begin{align}
		\nabla p^{n+1}
		&= -\frac{1}{\Delta t}\left(\gamma\widetilde{\mathbf{u}} - \widehat{\mathbf{u}}\right)
		      - \big[\big(\mathbf{u}-\mathbf{u}_0-\boldsymbol{\Omega}_0\times\mathbf{x}\big)\cdot\nabla\mathbf{u}\big]^{\star n+1}
		      - \big[\boldsymbol{\Omega}_0\times\mathbf{u}\big]^{\star n+1}
		\nonumber \\
		&\quad - \nu\nabla\times\nabla\times\mathbf{u}^{\star n+1}
		      + \mathbf{f}^{n+1},
		\label{eq:pressure-strong} \\[0.4em]
		\left.\frac{\partial p^{n+1}}{\partial n}\right|_{\Gamma_{D}}
		&= \mathbf{n}\cdot\Bigg[
		      \frac{\widehat{\mathbf{u}} - \gamma\mathbf{w}_{D}^{n+1}}{\Delta t}
		      - \big[\big(\mathbf{u}-\mathbf{u}_0-\boldsymbol{\Omega}_0\times\mathbf{x}\big)\cdot\nabla\mathbf{u}\big]^{\star n+1}
		      - \big[\boldsymbol{\Omega}_0\times\mathbf{u}\big]^{\star n+1}
		\nonumber \\
		&\quad \hphantom{\mathbf{n}\cdot\Bigg[}
		      - \nu\nabla\times\nabla\times\mathbf{u}^{\star n+1}
		      + \mathbf{f}^{n+1}\Bigg],
		\label{eq:pressure-neumann} \\[0.4em]
		\mathbf{u}^{\star n+1} &= \sum_{q=0}^{J-1}\beta_{q}\mathbf{u}^{n-q}
		= \begin{cases}
			\mathbf{u}^{n}, & \text{if } J = 1,\\[0.3em]
			2\mathbf{u}^{n} - \mathbf{u}^{n-1}, & \text{if } J = 2.
		\end{cases}
		\label{eq:extrapolation}
	\end{align}
\end{subequations}

Summing the split equations, \cref{eq:split-pressure,eq:split-velocity}, and using
the pressure gradient $\nabla p^{n+1}$ from \cref{eq:pressure-substep} gives the
velocity equation, \cref{eq:velocity-substep}.

\begin{subequations}
	\label{eq:velocity-substep}
	\begin{align}
		\frac{\gamma}{\Delta t}\mathbf{u}^{n+1}
		+ \big(\mathbf{u}^{n+1}-\mathbf{u}_0^{n+1}-\boldsymbol{\Omega}_0^{n+1}\times\mathbf{x}\big)\cdot\nabla\mathbf{u}^{n+1}
		+ \boldsymbol{\Omega}_0^{n+1}\times\mathbf{u}^{n+1}
		- \nu\nabla^{2}\mathbf{u}^{n+1}
		&= \frac{\widehat{\mathbf{u}}}{\Delta t} - \nabla p^{n+1} + \mathbf{f}^{n+1},
		\label{eq:velocity-mom} \\
		\mathbf{u}^{n+1}|_{\Gamma_{D}} &= \mathbf{w}_{D}^{n+1}.
		\label{eq:velocity-bc}
	\end{align}
\end{subequations}

Here, the diffusive term is treated implicitly, as this alleviates the severe
timestep restriction that an explicit treatment would impose \citep{karniadakisSpectralHpElement2005}.
However, treating the advection and pseudoforce terms implicitly as in \cref{eq:velocity-substep}
would make the system nonlinear and leave the velocity components coupled. Suitable treatments of these terms are therefore set out in
\cref{sec:meth:advection}.

\subsection{Explicit and Implicit Treatment of the Advection Term}
\label{sec:meth:advection}
Together, \cref{eq:pressure-substep,eq:velocity-substep} allow for the pressure and velocity to be solved separately, but the treatment of the advection and pseudoforce terms as written in \cref{eq:velocity-substep} couples the velocity components ($u$, $v$, $w$) which is computationally inefficient. In this section, an explicit and an implicit approach for handling the advection term are laid out. However, the pseudoforce term is always treated explicitly to avoid coupling the velocity components.

\noindent\textbf{Explicit discretisation of advection term}: Treating the advection term explicitly decouples the components and leads to a scalar Helmholtz problem for
each velocity component as seen in \cref{eq:velocity-helmholtz-strong}. As we therefore treat the diffusion term implicitly and the advection term explicitly, this is sometimes called implicit-explicit timestepping or IMEX; however, as the focus in this paper is the advection treatment, this is referred to henceforth as the explicit scheme where the term \textit{explicit} highlights the discretisation of the advection term.

\begin{equation}
	\frac{\gamma}{\Delta t}\mathbf{u}^{n+1}
	- \nu\nabla^{2}\mathbf{u}^{n+1}
	= \frac{\widehat{\mathbf{u}}}{\Delta t}
	- \big[\big(\mathbf{u}-\mathbf{u}_0-\boldsymbol{\Omega}_0\times\mathbf{x}\big)\cdot\nabla\mathbf{u}\big]^{\star n+1}
	- \big[\boldsymbol{\Omega}_0\times\mathbf{u}\big]^{\star n+1}
	- \nabla p^{n+1}
	+ \mathbf{f}^{n+1}.
	\label{eq:velocity-helmholtz-strong}
\end{equation}

The explicit scheme does have preferred numerical properties, such as the symmetric, positive-definite matrix with no time
dependency on the matrix coefficients \citep{wustenbergImplicitTimesteppingScaleresolved2025}. However, explicit 
treatment does introduce stability restrictions, i.e., a CFL limit which
imposes a maximum size for the timestep
\citep{karniadakisSpectralHpElement2005}.

\noindent\textbf{Implicit discretisation of advection term}: The timestep restriction may be relaxed by linearising the advection term as
$\big[\big(\mathbf{u}-\mathbf{u}_0-\boldsymbol{\Omega}_0\times\mathbf{x}\big)\cdot\nabla\mathbf{u}\big]^{n+1} \approx \big(\mathbf{u}-\mathbf{u}_0-\boldsymbol{\Omega}_0\times\mathbf{x}\big)^{\star n+1}\cdot\nabla\mathbf{u}^{n+1}$
\citep{simoUnconditionalStabilityLongterm1994}, since it can then be treated implicitly without coupling the velocity components. One downside of this linear-implicit approach, referred to
henceforth as the implicit scheme, is that it loses some of the favourable numerical properties of the explicit scheme. For example, it leads to time-dependent matrix coefficients, which increase the computational demand per timestep; for a comprehensive assessment of the numerics, see
\citep{simoUnconditionalStabilityLongterm1994,guermondVelocitycorrectionProjectionMethods2003,dongUnconditionallyStableRotational2010,wustenbergImplicitTimesteppingScaleresolved2025}. The resulting velocity equation under implicit treatment
is an advection-diffusion-reaction (ADR) equation for each velocity component, as in \cref{eq:velocity-adr-strong}.

\begin{equation}
	\frac{\gamma}{\Delta t}\mathbf{u}^{n+1}
	- \nu\nabla^{2}\mathbf{u}^{n+1}
	+ \big(\mathbf{u}-\mathbf{u}_0-\boldsymbol{\Omega}_0\times\mathbf{x}\big)^{\star n+1}\cdot\nabla\mathbf{u}^{n+1}
	= \frac{\widehat{\mathbf{u}}}{\Delta t}
	- \big[\boldsymbol{\Omega}_0\times\mathbf{u}\big]^{\star n+1}
	- \nabla p^{n+1}
	+ \mathbf{f}^{n+1}.
	\label{eq:velocity-adr-strong}
\end{equation}

It is worth highlighting that the MRF formulation is for the prescribed body motion and hence, the frame translating and angular velocities ($\mathbf{u}_0$ and $\mathbf{\Omega}_0$) are known at all timesteps. Further, as mentioned, we always treat the pseudoforce explicitly in both \cref{eq:velocity-helmholtz-strong,eq:velocity-adr-strong} to retain the decoupled
characteristics of $u$, $v$, $w$ and $p$, as in
\citep{karniadakisHighorderSplittingMethods1991,simoUnconditionalStabilityLongterm1994,dongUnconditionallyStableRotational2010,wustenbergImplicitTimesteppingScaleresolved2025}.
Implicit treatments of a similar Coriolis-type forcing term within coupled splitting schemes have been considered in
\citep{shettyPressurecorrectionSchemeRotational2011,sokolovAnalysisNumericalRealisation2008,sokolovDiscreteProjectionMethod2008,olshanskiiErrorAnalysisProjection2010,wuNewClassHigherorder2022},
although, without comparisons to corresponding explicit schemes, the trade-off
between accuracy, stability and computational cost is not readily assessed. Therefore, the current work focuses on the implicit treatment of the advection term, with implicit pseudoforce treatments left for future work. A stability restriction associated with this
pseudoforce may therefore be present in both the explicit and implicit schemes as discussed in the results section (\cref{sec:tc03,sec:tc06}). However, stability proofs for these velocity-correction schemes are
non-trivial. Formal proofs are available for the second-order scheme applied to
the unsteady Stokes equations
\citep{guermondVelocitycorrectionProjectionMethods2003,guermondErrorAnalysisFully2008,chenStabilityConvergenceAnalysis2019},
and for first-order schemes applied to the Navier--Stokes equations
\citep{dongUnconditionallyStableRotational2010,chenStabilityConvergenceAnalysis2019}.
To the best of the authors' knowledge, stability of the second-order scheme has
not been proved for the Navier--Stokes equations
\citep{chenStabilityConvergenceAnalysis2019,wustenbergImplicitTimesteppingScaleresolved2025}.
Extending these proofs to second order whilst including the effect of the moving reference frame is beyond
the scope of this work. Stability is therefore demonstrated numerically for
cases with (\crefrange{sec:tc03}{sec:tc10}) and without
(\crefrange{sec:tc05}{sec:tc07}) the pseudoforce, as is common for these schemes
in the absence of a formal proof
\citep{dongUnconditionallyStableRotational2010,guermondOverviewProjectionMethods2006,wustenbergImplicitTimesteppingScaleresolved2025}.

\subsection{Boundary conditions in the moving frame}
\label{sec:meth:outflow}

This section describes how boundary conditions are implemented within the MRF formulation for the NS equations.
We first describe Dirichlet, Neumann and Robin boundary conditions in \cref{sec:meth:bc-dnr}, before detailing in \cref{sec:meth:bc-hobc} how a high-order outflow condition \citep{dongConvectivelikeEnergystableOpen2015} has been implemented to be compatible with the MRF formulation.

\subsubsection{Dirichlet, Neumann and Robin Conditions}
\label{sec:meth:bc-dnr}

Dirichlet, Neumann and Robin boundary conditions are prescribed similarly in the stationary and MRF formulations of the NS equations, as both use the absolute velocity in the inertial frame, and the pressure does not change under a frame transformation.
Dirichlet conditions in the MRF therefore prescribe $\mathbf{w}_{D}$ as the absolute velocity on $\Gamma_{D}$ (\cref{eq:ns-mrf-bcd}).
If the relative velocity $\mathbf{u}_{\text{rel}}$ is prescribed instead, then $\mathbf{w}_{D} = \mathbf{u}_{\text{rel}} + \mathbf{u}_{0} + \boldsymbol{\Omega}_{0}\times\mathbf{x}$, which, for no-slip boundary conditions with the frame attached to the boundary, reduces to $\mathbf{w}_{D} = \mathbf{u}_{0} + \boldsymbol{\Omega}_{0}\times\mathbf{x}$.
Similarly, Neumann boundary conditions (\cref{eq:ns-mrf-bcn}) prescribe $\mathbf{w}_{N}$ as the normal gradient of the absolute velocity on $\Gamma_{N}$.
The Robin boundary condition is then a weighted combination of the Dirichlet and Neumann conditions, as in \cref{eq:ns-mrf-bcr}.

\subsubsection{High-order Outflow Condition}
\label{sec:meth:bc-hobc}

The equations of \cref{eq:ns-mrf} are solved over the domain $\Omega$, whose outflow region
is denoted $\Gamma_{O}$. A numerical instability is commonly observed at
$\Gamma_{O}$ when the flow reaching it contains vortices, or when the boundary
experiences backflow
\citep{dongPressureCorrectionScheme2015,dongConvectivelikeEnergystableOpen2015}.
The backflow instability typically appears once the Reynolds number reaches $\mathcal{O}(10^{2})$, and cannot be removed simply by reducing the timestep or refining the mesh
\citep{dongPressureCorrectionScheme2015,dongConvectivelikeEnergystableOpen2015}.
The instability can be avoided by placing $\Gamma_{O}$ far downstream, so that
the vortices dissipate before reaching it, although this requires an excessively large
mesh, much of it in far regions of little or no physical interest
\citep{dongRobustAccurateOutflow2014}. Further, the domain size needed for
stability grows with Reynolds number
\citep{dongRobustAccurateOutflow2014,dongPressureCorrectionScheme2015}. To
efficiently suppress the instability, \citet{dongConvectivelikeEnergystableOpen2015}
proposed \cref{eq:obc} on $\Gamma_{O}$.
\begin{equation}
	\nu D_{0}\frac{\partial\mathbf{u}}{\partial t} - p\mathbf{n} + \nu\,\mathbf{n}\cdot\nabla\mathbf{u} - \mathbf{E}
	= 0
	\qquad\text{on }\Gamma_{O}.
	\label{eq:obc}
\end{equation}
Here $\nu D_{0}\,\partial\mathbf{u}/\partial t$ is the inertia term, in which
$D_{0}$ is a non-negative constant whose reciprocal acts as a convection
velocity at the boundary \citep{dongConvectivelikeEnergystableOpen2015}. The
effective stress $\mathbf{E}$ is induced by the kinetic energy carried inward through
$\Gamma_{O}$ during backflow, which would otherwise cause uncontrolled growth in
the energy of the domain \citep{dongRobustAccurateOutflow2014,dongPressureCorrectionScheme2015}. Constructing $\mathbf{E}$
for the MRF leads to \cref{eq:obc-traction}.
\begin{subequations}
	\label{eq:obc-traction}
	\begin{align}
	\mathbf{E} &= \frac{1}{2}\Big[
	A|\mathbf{u}^{\star n+1}|^{2}\mathbf{n}
	+ B\big(\mathbf{n}\cdot\mathbf{u}^{\star n+1}\big)\mathbf{u}^{\star n+1}
	- (A+B)\big[\mathbf{n}\cdot\big(\mathbf{u}_{0}+\boldsymbol{\Omega}_{0}\times\mathbf{x}\big)^{\star n+1}\big]\mathbf{u}^{\star n+1}
	\Big]\Theta_{0}\big(u_{\text{rel},n}\big),
	\label{eq:obc-E} \\
	\Theta_{0}(u_{\text{rel},n}) &= \frac{1}{2}\left[1-\tanh\!\left(\frac{u_{\text{rel},n}}{\delta U_{0}}\right)\right],
	\label{eq:obc-switch} \\
	u_{\text{rel},n}
	&= \mathbf{n}\cdot\big(\mathbf{u}-\mathbf{u}_{0}-\boldsymbol{\Omega}_{0}\times\mathbf{x}\big)^{\star n+1}.
	\label{eq:obc-urel}
	\end{align}
\end{subequations}

The weights $A$ and $B$ must be non-negative and satisfy $A+B\geq1$ \citep{dongConvectivelikeEnergystableOpen2015}.
These weights select a member of the family of
\citet{dongPressureCorrectionScheme2015,dongConvectivelikeEnergystableOpen2015}, with the Nektar\texttt{++} default
of $A=1$, $B=0$ used throughout this work.
$\Theta_{0}$ is a smoothed step function, close to unity where its argument is
negative and vanishing elsewhere. In $\Theta_{0}$, $U_{0}$ is a characteristic
velocity scale and $\delta$ is a small non-dimensional constant controlling the
sharpness of the step \citep{dongConvectivelikeEnergystableOpen2015}. Two features of \cref{eq:obc-E} differ from the
stationary-frame condition of \citet{dongPressureCorrectionScheme2015} and
\citet{dongConvectivelikeEnergystableOpen2015}. First, the switch acts on the
relative normal velocity $u_{\text{rel},n}$. Second, the third term of \cref{eq:obc-E} keeps the
energy from growing as $\delta \to 0$
\citep{dongPressureCorrectionScheme2015,dongConvectivelikeEnergystableOpen2015} within the moving frame.

Applying \cref{eq:obc} to the pressure and velocity sub-steps of
\cref{eq:pressure-substep,eq:velocity-substep} gives one outflow condition for
each, \cref{eq:obc-substep-p} and \cref{eq:obc-substep-u} respectively
\citep{dongConvectivelikeEnergystableOpen2015}.
\begin{subequations}
    \label{eq:obc-substep}
    \begin{align}
        \begin{split}
        \nu D_{0}\bigg[
        \frac{\partial p^{n+1}}{\partial n}
        - \mathbf{n}\cdot\Big(
        \mathbf{f}^{n+1}
        &- \big[\big(\mathbf{u}-\mathbf{u}_{0}-\boldsymbol{\Omega}_{0}\times\mathbf{x}\big)\cdot\nabla\mathbf{u}\big]^{\star n+1}
        \\
        &\phantom{{}-{}}
        - \big[\boldsymbol{\Omega}_{0}\times\mathbf{u}\big]^{\star n+1}
        - \nu\nabla\times\nabla\times\mathbf{u}^{\star n+1}
        \Big)\bigg]
        + p^{n+1}
        \\
        &= \nu\,\mathbf{n}\cdot\nabla\mathbf{u}^{\star n+1}\cdot\mathbf{n}
        - \mathbf{n}\cdot\mathbf{E},
        \end{split}
        \label{eq:obc-substep-p} \\
        \frac{\partial\mathbf{u}^{n+1}}{\partial n}
        + \frac{\gamma D_{0}}{\Delta t}\mathbf{u}^{n+1}
        &= \frac{1}{\nu}\Big[
        p^{n+1}\mathbf{n}
        + \mathbf{E}
        - \nu\big(\nabla\cdot\mathbf{u}^{\star n+1}\big)\mathbf{n}
        \Big]
        + \frac{D_{0}}{\Delta t}\widehat{\mathbf{u}}.
        \label{eq:obc-substep-u}
    \end{align}
\end{subequations}
The parameter $D_{0}$ sets the form of \cref{eq:obc-substep-p,eq:obc-substep-u}. For $D_{0}>0$ both are Robin
\citep{dongConvectivelikeEnergystableOpen2015}, and for $D_{0}=0$ the pressure condition is Dirichlet and the
velocity condition Neumann
\citep{dongRobustAccurateOutflow2014,dongPressureCorrectionScheme2015,dongConvectivelikeEnergystableOpen2015}.
Both the $D_{0}>0$ and $D_{0}=0$ forms are used here, and both are referred to throughout as the high-order
outflow.

\subsection{Solution algorithm}
\label{sec:meth:algorithm}
The algorithm of the explicit and implicit schemes for the
three-dimensional Navier--Stokes equations is summarised in \cref{alg:mrf-vcs}.
Starting from the initial conditions, or from a restart, at $t^{n}$, both
schemes begin each timestep by evaluating the explicit terms, setting the
boundary conditions and solving the pressure Poisson equation. The algorithm
deviates at
\cref{alg:line:branch}, where the explicit scheme solves a Helmholtz equation
for each velocity component $u_{i}$, $i=1,2,3$, and the implicit scheme an ADR
equation, as in \cref{sec:meth:advection}. Assessing the accuracy, stability, and efficiency of the two
algorithms is then the focus of \cref{sec:results}.

\begin{algorithm}[h]
\caption{Explicit and implicit MRF velocity-correction schemes.}
\label{alg:mrf-vcs}
Initialise Flow Solver (explicit or implicit scheme) and MRF forcing\;
Set initial conditions $\mathbf{u}^{n}$, $p^{n}$\;
\While{$t < T_{\mathrm{final}}$}{
  Update Frame Velocities:\;
  \Indp $\mathbf{u}_{0}^{n}$, $\boldsymbol{\Omega}_{0}^{n}$ at $t^{n}$;\ $\mathbf{u}_{0}^{n+1}$, $\boldsymbol{\Omega}_{0}^{n+1}$ at $t^{n+1}$ (prescribed)\; \Indm
  Calc. Explicit Terms:\;
  \Indp advection, pseudoforce and diffusion terms [\cref{eq:pressure-strong}]\;
  $\mathbf{u}^{\star n+1}$ [\cref{eq:extrapolation}]\; \Indm
  Set Boundary Conditions at $t^{n+1}$:\;
  \Indp walls: $\mathbf{w}_{D}^{n+1}$ [\cref{eq:ns-mrf-bcd}], $\partial p^{n+1}/\partial n$ [\cref{eq:pressure-neumann}]\;
  outflow for pressure Poisson [\cref{eq:obc-substep-p}]\; \Indm
  Solve Pressure Poisson Equation:\;
  \Indp $p^{n+1}$ [\cref{eq:pressure-substep}]\; \Indm
  Set Outflow Velocity Condition [\cref{eq:obc-substep-u}]\;
  \eIf{explicit scheme\label{alg:line:branch}}{
    \For{$i = 1, 2, 3$}{
      Solve Helmholtz Equation for $u_i^{n+1}$ [\cref{eq:velocity-helmholtz-strong}]\;
    }
  }{
    \For{$i = 1, 2, 3$}{
      Solve ADR Equation for $u_i^{n+1}$ [\cref{eq:velocity-adr-strong}]\;
    }
  }
  $t^{n+1} \leftarrow t^{n} + \Delta t$\;
  $n \leftarrow n+1$\;
}
\end{algorithm}

\subsection{Spectral/hp Element Method Implementation}
\label{sec:implementation}
Both the explicit and implicit variants of the VCS are implemented within the
spectral/hp element method framework Nektar\texttt{++}
\citep{karniadakisSpectralHpElement2005,moxeyNektarEnhancingCapability2020}. In doing so, we
leverage the exponential convergence and the low numerical dissipation and dispersion properties of the method,
which make it suitable for high-fidelity simulations of unsteady flows over long
times \citep{karniadakisSpectralHpElement2005}. Within this method, the domain $\Omega$ is tessellated into a set of
non-overlapping elements, $\Omega = \cup_{e}\Omega^{e}$, and within each element
the solution $u$ is approximated by $u^{\delta}$, 

\begin{equation}
	u^{\delta} = \sum_{n=0}^{N} \hat{u}_{n}\,\phi_{n}\!\left(\left[\chi^{e}\right]^{-1}(\mathbf{x})\right),
	\label{eq:expansion}
\end{equation}
which is an expansion of basis functions $\phi_{n} \in \scrP^{\mathcal{P}}$, where $\scrP^{\mathcal{P}}$ is the set of polynomials up to order $\mathcal{P}$, and $\hat{u}_{n}$ are the expansion coefficients. 
The approximate solution is evaluated on a standard element $\Omega_{\text{std}}$, which is
related to $\Omega^{e}$ via an isoparametric mapping function such that $\mathbf{x} = \chi^{e}(\boldsymbol{\xi})$ for $\boldsymbol{\xi} \in \Omega_{\text{std}}$, with this mapping permitting
curvilinear elements. Further, Nektar\texttt{++} supports a wide variety of element shapes, namely segments in one dimension,
quadrilaterals and triangles in two dimensions, and hexahedra, prisms, pyramids and tetrahedra in three
dimensions, with either a nodal (Lagrange polynomial) or a modal (Legendre polynomial) basis \citep{moxeyNektarEnhancingCapability2020}; in this work the modal basis is used throughout. This class of
methods thus combines the geometric flexibility of low-order finite element methods
with the exponential convergence of spectral methods
\citep{karniadakisSpectralHpElement2005}.

For the spectral/hp element discretisation,
the $L^{2}$ inner product of \cref{eq:pressure-strong} is taken with the gradient of a test function $q$, and that of \cref{eq:velocity-helmholtz-strong,eq:velocity-adr-strong} with a test function $\upsilon$,
over $\Omega = \cup_{e}\Omega^{e}$.
With regard to the velocity test function, $\upsilon$, we generally require it to have at least a first-order derivative,
which is the Sobolev space $W^{1,2}(\Omega)$, and to be zero on the velocity Dirichlet boundaries, $\Gamma_{D}$, \cref{eq:ns-mrf-bcd}, which is sometimes said to be in $H^{1}_{0}(\Omega)$ \citep{moxeyNektarEnhancingCapability2020,karniadakisSpectralHpElement2005,wustenbergImplicitTimesteppingScaleresolved2025,dongRobustAccurateOutflow2014}.
On the Dirichlet boundaries, where a test function is zero, the boundary values are in general imposed by lifting, as described in \citet[\S2.2.3 and \S4.2.4]{karniadakisSpectralHpElement2005}.
The pressure test function, $q$, lies in $H^{1}(\Omega)$ and is not required to be zero on $\Gamma_{D}$, so that the pressure boundary condition on $\Gamma_{D}$, \cref{eq:pressure-neumann}, is retained, as shown next in \cref{eq:pressure-weak} \citep{karniadakisSpectralHpElement2005,wustenbergImplicitTimesteppingScaleresolved2025}.
Hence, $\upsilon \in H^{1}_{0}(\Omega)$ and $q \in H^{1}(\Omega)$, with both spaces defined in \cref{eq:sobolev}.
\begin{equation}
	H^{1}_{0}(\Omega) := \left\{ \upsilon \in H^{1}(\Omega) : \upsilon|_{\Gamma_{D}} = 0 \right\},
	\qquad
	H^{1}(\Omega) := W^{1,2}(\Omega) = \left\{ q \in L^{2}(\Omega) : D^{\alpha}q \in L^{2}(\Omega) \;\forall\, |\alpha| \leq 1 \right\}.
	\label{eq:sobolev}
\end{equation}
Taking the $L^{2}$ inner product of \cref{eq:pressure-strong} with $\nabla q$, integrating by parts, and applying the divergence-free condition and $\nabla\cdot(\nabla\times\nabla\times\mathbf{u}) = 0$, leads to \cref{eq:pressure-weak},
\begin{equation}
	\begin{aligned}
		\int_{\Omega}\nabla q\cdot\nabla p^{n+1}
		={} & -\int_{\Omega}q\,\nabla\cdot\left(
		      \frac{\widehat{\mathbf{u}}}{\Delta t}
		      - \big[\big(\mathbf{u}-\mathbf{u}_0-\boldsymbol{\Omega}_0\times\mathbf{x}\big)\cdot\nabla\mathbf{u}\big]^{\star n+1}
		      - \big[\boldsymbol{\Omega}_0\times\mathbf{u}\big]^{\star n+1}
		      + \mathbf{f}^{n+1}\right)
		\\
		    & + \int_{\Gamma_{D}}q\,\mathbf{n}\cdot\Bigg[
		      \frac{\widehat{\mathbf{u}} - \gamma\mathbf{w}_{D}^{n+1}}{\Delta t}
		      - \big[\big(\mathbf{u}-\mathbf{u}_0-\boldsymbol{\Omega}_0\times\mathbf{x}\big)\cdot\nabla\mathbf{u}\big]^{\star n+1}
		\\
		    & \hphantom{+ \int_{\Gamma}q\,\mathbf{n}\cdot\Bigg[}
		      - \big[\boldsymbol{\Omega}_0\times\mathbf{u}\big]^{\star n+1}
		      - \nu\nabla\times\nabla\times\mathbf{u}^{\star n+1}
		      + \mathbf{f}^{n+1}\Bigg]
		\\
		    & + \int_{\Gamma_{O}}q\,\frac{\partial p^{n+1}}{\partial n}.
	\end{aligned}
	\label{eq:pressure-weak}
\end{equation}
where the boundary condition in \cref{eq:pressure-neumann} appears in the boundary integral over $\Gamma_{D}$, and the outflow condition, \cref{eq:obc-substep-p}, appears in the integral over $\Gamma_{O}$ for $D_{0} > 0$, or is lifted for $D_{0} = 0$.
Taking the $L^{2}$ inner product of \cref{eq:velocity-helmholtz-strong,eq:velocity-adr-strong} with $\upsilon$, dividing by $\nu$, and integrating the diffusion term by parts, where the boundary term vanishes on $\Gamma_{D}$ as $\upsilon \in H^{1}_{0}(\Omega)$, leads to \cref{eq:velocity-helmholtz-weak} for the explicit scheme and \cref{eq:velocity-adr-weak} for the implicit scheme,
\begin{subequations}
	\label{eq:weak}
	\begin{align}
		\int_{\Omega}\nabla\upsilon\cdot\nabla\mathbf{u}^{n+1}
		+ \lambda\int_{\Omega}\upsilon\,\mathbf{u}^{n+1}
		={} & \frac{1}{\nu}\int_{\Omega}\upsilon\left(
		      \frac{\widehat{\mathbf{u}}}{\Delta t}
		      - \big[\big(\mathbf{u}-\mathbf{u}_0-\boldsymbol{\Omega}_0\times\mathbf{x}\big)\cdot\nabla\mathbf{u}\big]^{\star n+1}
		      - \big[\boldsymbol{\Omega}_0\times\mathbf{u}\big]^{\star n+1}
		      - \nabla p^{n+1}
		      + \mathbf{f}^{n+1}\right)
		\nonumber \\
		    & + \int_{\Gamma_{O}}\upsilon\,\frac{\partial\mathbf{u}^{n+1}}{\partial n},
		\label{eq:velocity-helmholtz-weak} \\[0.4em]
		\int_{\Omega}\nabla\upsilon\cdot\nabla\mathbf{u}^{n+1}
		+ \lambda\int_{\Omega}\upsilon\,\mathbf{u}^{n+1}
		& + \frac{1}{\nu}\int_{\Omega}\upsilon\,\big(\mathbf{u}-\mathbf{u}_0-\boldsymbol{\Omega}_0\times\mathbf{x}\big)^{\star n+1}\cdot\nabla\mathbf{u}^{n+1}
		\nonumber \\
		={} & \frac{1}{\nu}\int_{\Omega}\upsilon\left(
		      \frac{\widehat{\mathbf{u}}}{\Delta t}
		      - \big[\boldsymbol{\Omega}_0\times\mathbf{u}\big]^{\star n+1}
		      - \nabla p^{n+1}
		      + \mathbf{f}^{n+1}\right)
		      + \int_{\Gamma_{O}}\upsilon\,\frac{\partial\mathbf{u}^{n+1}}{\partial n}.
		\label{eq:velocity-adr-weak}
	\end{align}
\end{subequations}
where $\lambda = \gamma/(\nu\Delta t)$, and, as in \cref{eq:pressure-weak}, the outflow condition, \cref{eq:obc-substep-u}, appears in the integral over $\Gamma_{O}$.
Using the Galerkin method, the test functions are from the same polynomial space as the
basis functions; here, we use the continuous 
Galerkin formulation which ensures the expansions are continuous across element boundaries, i.e.
$u^{\delta} \in C^{0}(\Omega)$ \citep{moxeyNektarEnhancingCapability2020,wustenbergImplicitTimesteppingScaleresolved2025}.
As mentioned, $\Omega^{e}$ is mapped to the standard element $\Omega_{\text{std}}$, and so the integrations in \cref{eq:pressure-weak,eq:weak} are taken over
$\Omega_{\text{std}}$. Nektar\texttt{++} supports several quadrature point distributions on the standard element, including Gauss--Lobatto--Legendre (GLL) and Gauss--Radau points \citep{moxeyNektarEnhancingCapability2020}. In this work, $Q$ GLL points are typically used, allowing for exact integration of polynomials up to $\scrP^{2Q-3}$ \citep{lahootiDiscontinuousGalerkinSimulation2025,karniadakisSpectralHpElement2005}, with Gauss--Radau points in the collapsed direction of the triangular and prismatic elements \citep{karniadakisSpectralHpElement2005,wustenbergImplicitTimesteppingScaleresolved2025}.
For linear problems, the inner product of two polynomials of order $\mathcal{P}$ or less requires $Q = \mathcal{P}+2$ quadrature points to integrate exactly \citep{lahootiDiscontinuousGalerkinSimulation2025,karniadakisSpectralHpElement2005}.
To reduce numerical aliasing errors, the non-linear term is integrated exactly with $Q = 3\mathcal{P}/2 + 2$ \citep{lahootiDiscontinuousGalerkinSimulation2025}.
Finally, when the flow is under-resolved Nektar\texttt{++} provides both spectral vanishing viscosity (SVV) and gradient jump penalisation
(GJP) for numerical stabilisation \citep{kirbyStabilisationSpectralHp2006,mouraSpatialEigenanalysisSpectral2020,mouraGradientJumpPenalty2022}, with SVV used in \cref{sec:tc07,sec:tc10}. For further details of the spectral/hp element method implementation in Nektar\texttt{++} we refer to \citet{karniadakisSpectralHpElement2005}, and for the linear-implicit implementation in the stationary frame, along with its computational performance, we refer to \citet{wustenbergImplicitTimesteppingScaleresolved2025}.

\section{Results} \label{sec:results}
This section presents several test cases to examine the performance and accuracy 
of the developed linear-implicit algorithm and to demonstrate its stability gains. 
In particular, we aim to show how far the linear-implicit treatment of the advection 
term in the MRF formulation allows the time-step size to be increased compared 
with its explicit treatment. The test cases are chosen from benchmark problems 
with analytical solutions where available, or with well-established reference 
solutions in the literature, and cover pure translation, pure rotation, and 
combined translation and rotation. For simplicity in discussing and presenting 
the results, we use ``Explicit'' to refer to the NS formulation with explicit time 
discretisation of the advection term, and ``Implicit'' to refer to the proposed 
linear-implicit treatment of the advection term. Obviously, in both cases, the diffusion 
terms are treated implicitly.

\subsection{Stokes' problems}
\label{sec:tc01-tc02}
For the first test case, we consider Stokes' first and second problems. As these 
problems are viscosity-dominated flows with a negligible contribution from the 
advection term, they allow us to test the proposed algorithm in this limiting 
case. Since advection is negligible, the explicit and implicit 
algorithms are expected to behave exactly the same, as will be demonstrated next.
Stokes' first problem is a plate that is impulsively
accelerated from rest to a constant speed $U_0$ in the $x$-direction at $t=0$,
in an otherwise quiescent fluid of kinematic viscosity $\nu$. The no-slip
condition at the plate causes the fluid particles immediately at the plate to
move at $U_0$, and the viscosity is the only mechanism that spreads the effect into the surrounding fluid. Under these conditions the NS equations reduce to
the diffusion equation given in \cref{eq:tc01-pde}, along with its initial and
boundary conditions \citep{schlichtingBoundarylayerTheory2017}:
\begin{figure}[pos=!htbp]
	\centering
    \includegraphics{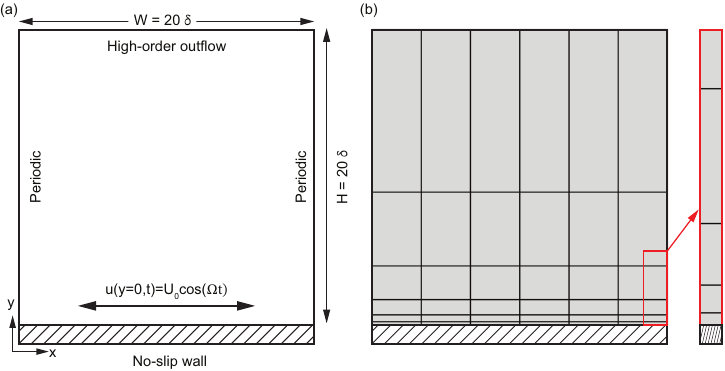}
    \caption{Stokes' problems, showing (a) a schematic of the domain, of height
    $H$ and width $W$, with a no-slip plate at $y=0$, periodic transverse
    boundaries and a high-order outflow at the top. The plate velocity for both
    cases is shown as $u(y=0,t)=U_{0}\cos(\Omega t)$, where Stokes' first problem 
    corresponds to $\Omega=0$. (b) Computational mesh of $6\times6$ high-order quadrilateral
    elements in the $x$--$y$ plane. The mesh inset shows a zoom of the near-wall
    region.}
	\label{fig:stokes-schematic}
\end{figure}
\begin{equation}
	\frac{\partial u}{\partial t} = \nu\,\frac{\partial^{2} u}{\partial y^{2}},
	\qquad
	u(y,t=0) = 0 \ (y \geq 0), \quad u(y=0,t) = U_0 \ (t > 0), \quad u \to 0 \ (y \to \infty).
	\label{eq:tc01-pde}
\end{equation}
An analytical solution to this equation can be found
\citep{schlichtingBoundarylayerTheory2017} and is given in \cref{eq:tc01-exact} as
\begin{equation}
	\frac{u(\eta,t)}{U_0} = \textit{erfc}(\eta) ,
	\label{eq:tc01-exact}
\end{equation}
where $\textit{erfc}$ is the complementary error function. The solution is
written in terms of the similarity variable $\eta = y/\delta$, where the
characteristic penetration depth $\delta = 2\sqrt{\nu t}$ measures how far the motion of the
plate has diffused into the fluid at time $t$.

Stokes' second problem is similar to Stokes' first problem, but instead of an 
impulsive motion, the plate undergoes an oscillatory motion with 
$u(y=0,t) = U_0\cos(\Omega t)$. The analytical solution is now given in \cref{eq:tc02-exact} 
\citep{schlichtingBoundarylayerTheory2017}, again in terms
of $\eta = y/\delta$ but with the characteristic depth of 
$\delta = \sqrt{2\nu/\Omega}$, 
\begin{equation}
	\frac{u(\eta,t)}{U_0}
	= \mathrm{e}^{-\eta}\cos(\Omega t - \eta) .
	\label{eq:tc02-exact}
\end{equation}

The schematic for these cases is shown within \cref{fig:stokes-schematic}(a),
where the constant velocity case (Stokes' first problem) occurs under $\Omega=0$.
The Reynolds number is defined as $Re=U_0\delta/\nu$, with $U_0=\delta=1$ used in the present simulations.
Here $\delta$ is the characteristic depth, i.e.\ $\delta=2\sqrt{\nu t}$ for the first
problem evaluated at final time $t=T$ and $\delta=\sqrt{2\nu/\Omega}$ for the second problem.
The numerical set-up is configured to
ensure $Re$ is not large enough to trigger instabilities which the analytical
solution cannot capture. For the translating plate the critical Reynolds number
is in range of $2913\le Re\le2971$ \citep{luchiniLinearStabilityReceptivity2001}. For
the oscillating plate a first critical value of $Re = 85$ is reported, with the
experimental value ranging around $100$
\citep{blondeauxRevisitingMomentaryStability2021}. For consistency the Reynolds number is kept to
$Re=40$ for both cases, less than half the value at which an instability is
expected to develop for the second problem. For $Re=40$ with $\delta=1$, the final time
of Stokes' first problem is $T=10$ and the oscillation frequency of Stokes' second
problem is $\Omega=0.05$. 

The domain dimensions must be chosen such that the computational domain represents the semi-infinite one; in particular, the height $H$ must be sufficient for the viscous layer not to interact
with the upper boundary by the final time. For the translating case, $H=10\delta$
is a common choice
\citep{luchiniLinearStabilityReceptivity2001,baleOnesidedDirectForcing2021},
whereas for the oscillating plate a bounded domain recovers the stability
properties of the Stokes layer only for heights above about $14\delta$
\citep{blennerhassettLinearStabilityHighfrequency2006}. In the present set-up, the same domain with height and width of $H=W=20\delta$ (\cref{fig:stokes-schematic}(a)), which satisfies the above conditions, is used for both cases. 

The computational domain is shown in \cref{fig:stokes-schematic}(a), where the transverse
boundaries are periodic and the top boundary is a high-order outflow (\cref{sec:meth:outflow}). Thirty-six high-order quadrilateral elements are used to tessellate the domain, as shown in
\cref{fig:stokes-schematic}(b). Finally, we 
should emphasise that while the simplified NS equations of \cref{eq:tc01-pde} are used to
derive the analytical solutions, in our numerical simulations we solve the
full Navier--Stokes equations.
\begin{figure}[pos=phtb!]
	\centering
	\includegraphics{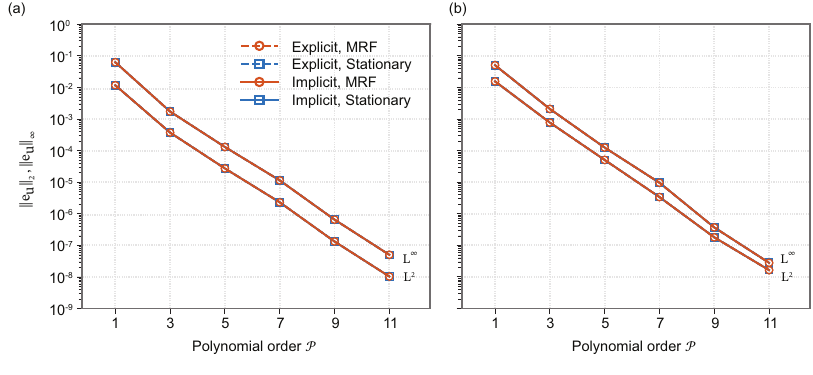}
    \caption{Time-averaged $L^{2}$ and $L^{\infty}$ norms of the velocity error, $\|{e}_u\|_{2}$ and $\|{e}_u\|_{\infty}$, plotted against polynomial order for (a)
	Stokes' first problem and (b) Stokes' second problem. Dashed lines: explicit
	scheme; solid lines: implicit scheme; square markers: stationary
	frame formulation; circle markers: MRF formulation. The timestep size is $\Delta t = 10^{-3}$ in both.}
	\label{fig:spatial-pair}
\end{figure}
\begin{figure}[pos=!hptb]
	\centering
	\includegraphics{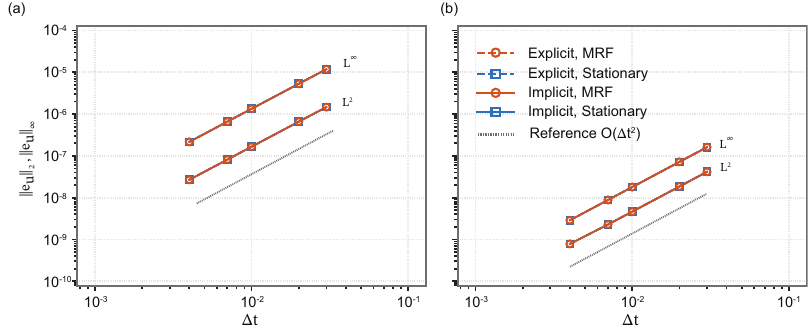}
	\caption{Temporal order of accuracy for (a)
	Stokes' first problem and (b) Stokes' second problem, both at
	$\mathcal{P}=15$. The error is averaged over $1\le t\le10$ in (a) and over
	an oscillation period in (b). Dashed lines: explicit scheme; solid lines: implicit
	scheme; square markers: stationary frame formulation; circle
	markers: MRF formulation. The grey
	dotted line is the reference $\mathcal{O}(\Delta t^{2})$.}
	\label{fig:temporal-pair}
\end{figure}
To enable a thorough analysis, for each problem, first we solved the
Navier--Stokes equations using the MRF formulation with explicit and implicit 
schemes. We additionally solved them in the stationary 
frame without the MRF formulation, where the effect of wall motion is enforced
via the Dirichlet boundary conditions at the wall. The error for each of these cases is computed against the analytical solutions of \cref{eq:tc01-exact,eq:tc02-exact} as ${e}_u=u-u_{\text{analytical}}$.
The $L^{2}$ and $L^{\infty}$ norms of the velocity error are averaged over
$1\le t\le10$ for the translating plate (Stokes' first problem) and over an oscillation period for the
oscillating plate (Stokes' second problem) and plotted for both problems in \cref{fig:spatial-pair}.
The errors fall exponentially with polynomial order, from $\mathcal{P}=1$ to $11$, as expected for the
spectral/hp discretisation. The four combinations of implicit and explicit schemes and
stationary and MRF formulations lie on one another at every order plotted, as expected. 
This is because advection has no effect in these flows, and thus, as demonstrated, 
the computational algorithm leads to exactly the same outcome regardless of whether 
the advection term is treated explicitly or implicitly. Furthermore, it is worth
emphasising that, since the advection term has no influence and the timestep is
controlled by the restriction imposed by viscosity, no increase in timestep size
can be achieved with the implicit treatment of the advection term, again as expected. On that note, it is worth mentioning that a timestep size of $\Delta t = 10^{-3}$ is used for
both Stokes' problems.

We also examined the temporal order of accuracy for these problems where for the 
spatial discretisation we used polynomial order $\mathcal{P}=15$ for both Stokes' problems. \Cref{fig:temporal-pair} shows both 
problems recovering the second-order accuracy of the timestepping
scheme, with the four configurations again indistinguishable. Taken together,
the two problems confirm that the proposed scheme captures unsteady viscous boundary
layers accurately and has consistent behaviour in the limiting case where 
advection is negligible. 

\subsection{Flow over a stationary cylinder}
\label{sec:tc05}
The next case is the flow over a stationary circular cylinder at $Re = 500$, run in two
dimensions as it was by \citet{dongUnconditionallyStableRotational2010} and
\citet{wustenbergImplicitTimesteppingScaleresolved2025}.
We note that restricting the wake to two dimensions at this Reynolds number
suppresses the three-dimensional instabilities it would otherwise develop. Thus, the
flow over a cylinder in three dimensions and the spanwise instabilities
that develop are instead considered in \cref{sec:tc09}. 
\begin{figure}[pos=!htb]
\centering
\includegraphics{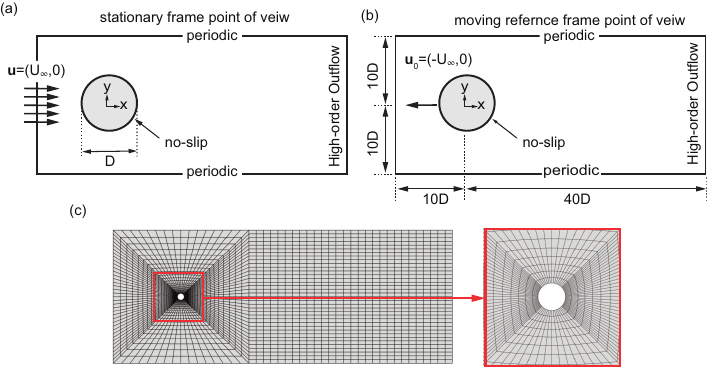}
\caption{Schematic of flow over a two-dimensional cylinder: (a) stationary
frame set-up, (b) moving reference frame set-up and (c) mesh and its zoom
view near the cylinder. The cylinder has diameter $D$ and the domain
spans $[-10,40]D\times[-10,10]D$. The cylinder surface is no-slip, the upper and
lower boundaries are periodic and a high-order outflow is applied at the
downstream boundary.}
\label{fig:tc05-schematic}
\end{figure}
\begin{figure}[pos=!htb]
	\centering
	\includegraphics{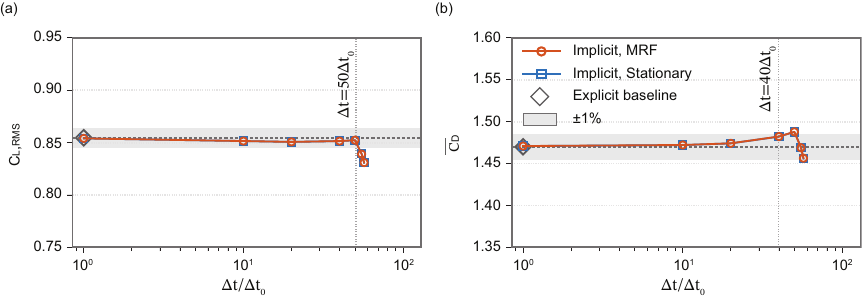}
	\caption{Variation of predicted force coefficients with timestep
	size for flow over a cylinder at $Re = 500$ using polynomial order $\mathcal{P} = 6$. (a) Root-mean-square lift coefficient $C_{L,\mathrm{RMS}}$ and (b) Time-averaged drag coefficient $\overline{C_D}$. The coefficients are averaged over $t^{*}\in[250,1200]$. Solid lines: implicit scheme; square markers: stationary frame formulation; circle markers: MRF formulation; diamond marker: explicit baseline at $\Delta t = \Delta t_{0} = 10^{-3}$. The shaded band is $\pm 1\%$ of the explicit baseline.}
\label{fig:tc05-forces}
\end{figure}

We set up and solve the problem using both the stationary and moving reference frame (MRF) points of view as shown  schematically in \cref{fig:tc05-schematic}(a) and \cref{fig:tc05-schematic}(b), respectively. In the stationary frame the free stream enters the domain as a uniform inflow and flows over the stationary cylinder (\cref{fig:tc05-schematic}(a)).
In the moving frame approach, however, the cylinder moves with the frame velocity $\mathbf{u}_{0}=(-U_\infty,0)$, as depicted in \cref{fig:tc05-schematic}(b).
The boundary conditions are the no-slip condition at the cylinder, periodic boundary conditions on the
upper and lower boundaries and the high-order outflow boundary condition (\cref{sec:meth:outflow}) at the outlet.
Lengths are normalised with the cylinder diameter $D$,
velocities using the free-stream speed $U_\infty$, and time with the convective
unit time $D/U_\infty$.
For the spatial discretisation, 2880 high-order quadrilateral elements 
with $\mathcal{P}=6$ are used (\cref{fig:tc05-schematic}(c)) \citep{wustenbergImplicitTimesteppingScaleresolved2025}.
Each run begins from the same developed shedding field at $t^{*} = 200$ and is
continued over an extended time period of $t^{*} = 1200$. The explicit limit $\Delta t_{0}$ is the
largest timestep at which the explicit scheme remains stable, or the timestep at
which the Courant--Friedrichs--Lewy (CFL) number reaches unity, whichever is smaller. It is worth mentioning that the CFL number of in spectral/hp element discretisation can be estimated \Citep{karniadakisSpectralHpElement2005} as:
\begin{equation}
	\mathrm{CFL} \approx \max_{e}\left|V^{e}\right|
	\frac{c_{\lambda}\mathcal{P}^{2}}{h^{e}}\,\Delta t ,
	\qquad c_{\lambda} = 0.2 ,
	\label{eq:cfl}
\end{equation}
where $\mathcal{P}$ is the polynomial order, $V^{e}$ is the velocity on standard element $e$ and
$h^{e}$ measures the size of element $e$.
Here the explicit scheme is stable up to $\Delta t_{0} = 10^{-3}$, as in
\citep{wustenbergImplicitTimesteppingScaleresolved2025}, at which the peak CFL
number is $0.81$. The time-averaged drag
coefficient $\overline{C_D}$ and the root-mean-square lift coefficient
$C_{L,\mathrm{RMS}}$ are
taken over $t^{*} \in [250,1200]$. For the explicit baseline at the stability limit
$\Delta t_{0} = 10^{-3}$, we recover the $\overline{C_D}$ and $C_{L,\mathrm{RMS}}$
of \citep{wustenbergImplicitTimesteppingScaleresolved2025} to $0.10\%$ and $0.37\%$ respectively.

The implicit scheme tolerates a timestep far larger than $\Delta t_{0}$, becoming unstable in both frames at timesteps beyond $60\,\Delta t_{0}$. The forces remain within $1\%$ of the explicit baseline values up to $50\,\Delta t_{0}$ for $C_{L,\mathrm{RMS}}$ (\cref{fig:tc05-forces}(a)) and up to
$40\,\Delta t_{0}$ for $\overline{C_D}$ (\cref{fig:tc05-forces}(b)), while beyond
$50\,\Delta t_{0}$ both force coefficients show a steep drop as shown in \cref{fig:tc05-forces}. Therefore, we can conclude that whilst the implicit scheme is stable up to $60 \Delta t_{0}$, it
may behave unpredictably and lose accuracy beyond $40 \Delta t_{0}$, where $\overline{C_D}$ first deviates by more than $1\%$ from the baseline. It is also worth noting that the stationary- and moving-frame forces are indistinguishable across the full timestep range.

\begin{figure}[pos=!htb]
	\centering
	\includegraphics{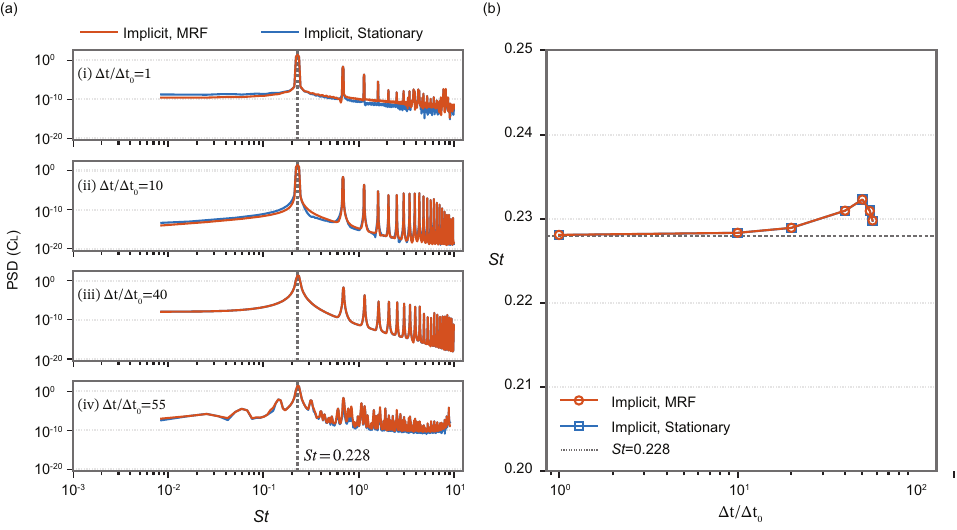}
	\caption{Lift spectra and shedding frequency for flow over a circular
        cylinder at $Re=500$ using polynomial order $\mathcal{P}=6$. (a) power spectral density (PSD) of the lift coefficient at
	$\Delta t/\Delta t_{0} = 1$, $10$, $40$ and $55$, and (b) dominant
Strouhal number against timestep.}
	\label{fig:tc05-psd}
\end{figure}

The shedding frequency shows a similar sensitivity to the timestep as the forces do (\cref{fig:tc05-psd}). At $\Delta t_{0}$ the lift 
spectrum is dominated by the shedding peak, resulting in the Strouhal number $St = fD/U_\infty \approx 0.228$ in both frames, where $f$ is the dominant shedding frequency (\cref{fig:tc05-psd}(a)). The predicted $St$ is within about $1\%$ of the two-dimensional $St$--$Re$ fit of Henderson reported by
\citet{wenTwodimensionalVortexShedding2001}. For the implicit scheme, the $St$ rises with timestep up to $50\Delta t_{0}$, increasing to $0.232$ (\cref{fig:tc05-psd}(b)).
Beyond this timestep, the $St$ suddenly begins to decrease, approaching
the baseline value of $0.228$, but as seen for the forces, at such high timestep sizes the
results are inaccurate and the scheme outcome may not be reliable. Additionally, it is worth highlighting that as for the forces, the Strouhal number is indistinguishable across the stationary
and MRF frames across the full timestep range.

\begin{figure}[pos=!htb]
	\centering
	\includegraphics{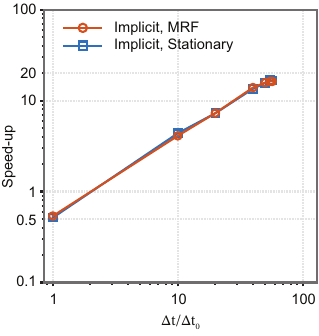}
	\caption{Wall-clock speed-up $S$ (\cref{eq:speedup}) of the implicit scheme
        against $\Delta t/\Delta t_{0}$ for flow over a cylinder at $Re=500$ using polynomial order $\mathcal{P}=6$. Square markers: stationary frame formulation; Circle markers: MRF formulation.}
	\label{fig:tc05-cost}
\end{figure}

To assess the computational performance of the proposed scheme, we next compare the
speed-up,
\begin{equation}
    S = \frac{T^e_{\mathrm{Wall-clock}}}{T^i_{\mathrm{Wall-clock}}} ,
	\label{eq:speedup}
\end{equation}
where $T^e_{\mathrm{Wall-clock}}$ and $T^i_{\mathrm{Wall-clock}}$ are the wall-clock times the explicit scheme at $\Delta t_{0}$ and the implicit scheme at
$\Delta t$ require to simulate the same physical interval (\cref{fig:tc05-cost}). At the baseline timestep, $\Delta t_{0}$, the
implicit scheme is approximately twice as slow as the explicit scheme. This is because
the implicit scheme is more computationally demanding per timestep. However, the speed-up
then grows with increasing timestep size, as the additional cost per timestep of the
implicit treatment of the advection term is offset by the smaller number of timesteps
required to reach a given simulation time. At $40\Delta t_{0}$, the largest timestep at
which both force coefficients remain within $1\%$ of the baseline, the speed-up reaches
about $14$ in both frames. At
$50\Delta t_{0}$, where the drag has exceeded $1\%$, the speed-up reaches
about $16$ and beyond that it saturates (\cref{fig:tc05-cost}). To summarise, the MRF
implicit scheme reproduces the forces and shedding frequency to about $1\%$ of the
reference solution for timestep sizes up to $40\Delta t_{0}$, and speeds up the
simulation by up to a factor of $14$ without loss of accuracy.

\subsection{Three-dimensional cylinder wake}
\label{sec:tc09}

\begin{figure}[pos=!htb]
	\centering
	\includegraphics{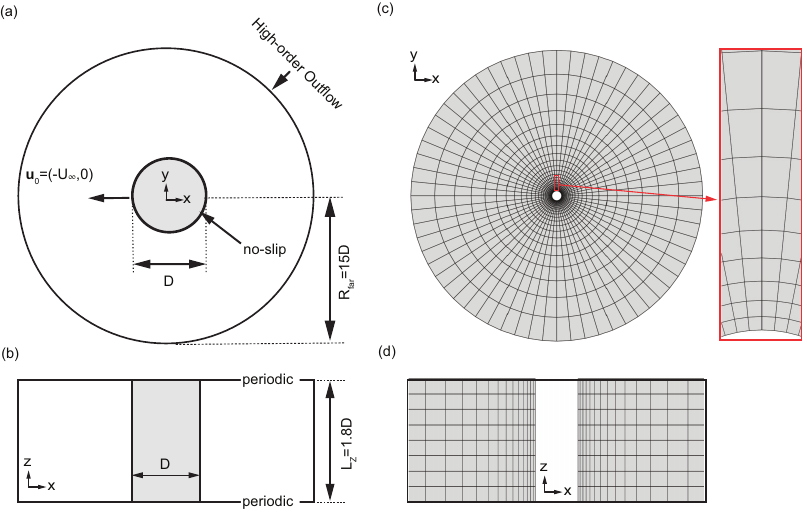}
    \caption{Schematic of the computational domain (a,b) and the mesh (c,d) for flow over a 3D cylinder at $Re=300$ in the moving reference frame using polynomial order $\mathcal{P}=4$. (a,c) $x\text{--}y$ view. (b,d) $x\text{--}z$ view. The cylinder has diameter $D$ and the domain has a radius of $15D$ and a span	of $L_z = 1.8D$. The cylinder boundary is no-slip, the spanwise ends are periodic and a high-order outflow is applied throughout the far-field boundary. The frame moves with the cylinder at $\mathbf{u}_{0}=(-U_\infty,0,0)$. The mesh inset shows a zoom of the near-wall region.}
\label{fig:tc09-schematic}
\end{figure}

In this section, we consider the three-dimensional version of the flow over a
cylinder (\cref{sec:tc05}) at $Re = 300$ to investigate the accuracy of the proposed implicit scheme when three-dimensional wake instabilities are present. Two secondary
instabilities of the K\'arm\'an vortex street exist at this Reynolds number,
mode A and mode B
\citep{williamsonVortexDynamicsCylinder1996,barkleyThreedimensionalFloquetStability1996}.
Mode A is a long-wavelength structure of about $3$ to $5D$, while mode B is a smaller-scale structure, with a wavelength of about $0.8$ to $1.2D$ \citep{williamsonVortexDynamicsCylinder1996,barkleyThreedimensionalFloquetStability1996,posdziechNumericalSimulationFlow2001}. The Reynolds number, spanwise
length ($L_z$) and radial domain are matched to
\citet{balachandarPropertiesMeanRecirculation1997}, at $Re = 300$,
$L_z = 1.8D$ and a $15D$ radial domain as shown in
\cref{fig:tc09-schematic}(a,b).
Using $L_z = 1.8D$ allows two mode B wavelengths to be captured but no mode A wavelength \citep{posdziechNumericalSimulationFlow2001}. Therefore, this choice of spanwise length allows the scheme to be assessed for these secondary instabilities without further complicating the physics. The computational domain is a circular domain in the $x\text{--}y$ plane, which is discretised using $1408$ quadrilateral elements per plane, extruded into eight spanwise elements to give 11,264 hexahedra, as shown in \cref{fig:tc09-schematic}(c,d). As in \cref{sec:tc05}, the free stream is imposed through the frame velocity $\mathbf{u}_{0} = (-U_\infty,0,0)$, the fluid being otherwise at rest. The cylinder surface is no-slip, the high-order outflow of \cref{sec:meth:outflow} is applied throughout the far field boundary, and the spanwise ends are periodic. Finally, the same non-dimensionalisation is used as for the two-dimensional cylinder in \cref{sec:tc05}.

To isolate mode B, the velocity field is decomposed into Fourier modes along
the periodic span \citep{hendersonNonlinearDynamicsPattern1997} as
\begin{equation}
  \mathbf{u}(x,y,z,t) = \sum_{q=-\infty}^{\infty}\hat{\mathbf{u}}_q(x,y,t)\,e^{\mathrm{i}2\pi qz/L_z},
  \qquad
  \hat{\mathbf{u}}_q = \frac{1}{L_z}\int_0^{L_z}\mathbf{u}\,e^{-\mathrm{i}2\pi qz/L_z}\,\mathrm{d}z,
\end{equation}
where mode $q$ has a spanwise wavelength of $L_z/q$. Since the spanwise length
holds two mode B wavelengths ($q=2$), its kinetic
energy is
\begin{equation}
  E_2(t) = \frac{1}{2}\int_{\Omega}|\hat{\mathbf{u}}_2|^2\,\mathrm{d}\Omega,
\end{equation}
where $\Omega$ is the region of the $x$--$y$ plane formed by the elements whose
centres lie in $0.5 \le x^* \le 10$ and $|y^*| \le 4$. The time-averaged energy
is then computed as
$\langle E_2\rangle = \frac{1}{T}\int_{t_0}^{t_0+T} E_2(t)\,\mathrm{d}t$.

Each simulation, including the explicit baseline, restarts from the explicit scheme solution with
$\Delta t_{0}$ at $t^* \approx 220$, and is advanced for twenty-five
shedding cycles at its own timestep and averaged over the last ten. First, we
conducted a convergence study on the polynomial orders using
$\mathcal{P} = 3$, $4$ and $5$. Between $\mathcal{P} = 3$ and
$\mathcal{P} = 5$ the time-averaged mode B energy $\langle E_2\rangle$ changes
by $3.7\%$, whereas between $\mathcal{P} = 4$ and $\mathcal{P} = 5$ it changes
by $1.0\%$ (\cref{tab:tc09-pconv}), and thus we used $\mathcal{P} = 4$ for the rest of
the simulations. At this polynomial order ($\mathcal{P} = 4$), the largest stable
timestep for the explicit scheme is $\Delta t_{0} = 3\times10^{-3}$, which
corresponds to a CFL number of $0.47$. We also conducted a convergence study on the number of elements in the spanwise direction, doubling the number of elements over the span to 16, for which the results remained unchanged, and thus we carried on the simulations with eight elements.

\begin{table}[pos=!htb]
	\centering
	\caption{Time-averaged mode B energy $\langle E_2\rangle$ at polynomial
	orders $\mathcal{P}=3$, $4$ and $5$, with its difference from
	$\mathcal{P} = 5$, for the three-dimensional cylinder at $Re = 300$ in the
	moving reference frame. The forces change by at most $1\%$ relative to
	$\mathcal{P} = 4$ and are not tabulated.}
	\label{tab:tc09-pconv}
	\begin{tabular}{@{}lrr@{}}
		\toprule
		$\mathcal{P}$ & $\langle E_2\rangle$ & $\Delta$ from $\mathcal{P} = 5$ \\
		\midrule
		$3$ & $5.827\times10^{-2}$ & $+3.7\%$ \\
		$4$ & $5.671\times10^{-2}$ & $+1.0\%$ \\
		$5$ & $5.617\times10^{-2}$ & ---      \\
		\bottomrule
	\end{tabular}
\end{table}

\begin{figure}[pos=!htb]
	\centering
	\includegraphics{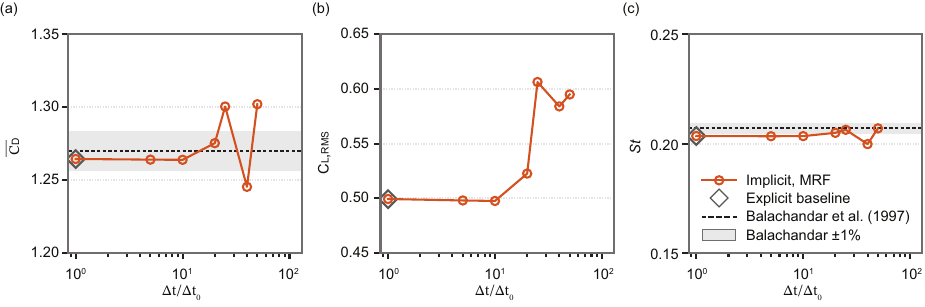}
	\caption{(a) The time-averaged drag coefficient $\overline{C_D}$, (b) the root-mean-square lift coefficient $C_{L,\mathrm{RMS}}$ and (c) the Strouhal number $St$ against timestep over the range $\Delta t_0$ to $50\Delta t_{0}$, for the MRF implicit scheme. All data correspond to simulations with $Re = 300$, $L_z = 1.8D$ and	polynomial order $\mathcal{P} = 4$. Each value is averaged over ten shedding cycles, and $St$ is computed over the same cycles.}
	\label{fig:tc09-forces}
\end{figure}

At $\Delta t_{0}$, the explicit scheme is within $1\%$ in $\overline{C_D}$ (\cref{fig:tc09-forces}(a)) and $2\%$ in $St$ (\cref{fig:tc09-forces}(c)) of the results of \citet{balachandarPropertiesMeanRecirculation1997}, and within $0.5\%$ of the experimental $St$ of $0.203$ \citep{williamsonVortexDynamicsCylinder1996}. At the same timestep the implicit scheme is within $0.04\%$ of the explicit
scheme in $\overline{C_D}$, $C_{L,\mathrm{RMS}}$ and $St$
(\cref{fig:tc09-forces}(a)--(c)).

The accuracy is maintained up to $10\Delta t_{0}$, where $\overline{C_D}$
changes by less than $0.05\%$ and $C_{L,\mathrm{RMS}}$ by less than $0.4\%$.
However, at $20\Delta t_{0}$, $\overline{C_D}$ has risen by $0.9\%$ and
$C_{L,\mathrm{RMS}}$ by $4.7\%$ (\cref{fig:tc09-forces}(a),(b)), followed by
a noticeable jump from $20$ to $25\Delta t_{0}$. The Strouhal
number is less sensitive and remains with $1\%$ of the explicit baseline over $\Delta t_{0}$ to $25\Delta t_{0}$ (\cref{fig:tc09-forces}(c)).

\begin{figure}[pos=!htb]
	\centering
	\includegraphics{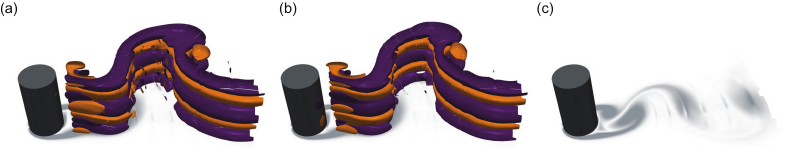}
	\caption{Isosurfaces of normalised streamwise vorticity
	$\omega^{*}_x = \pm0.5$ for simulations with (a)  explicit scheme with $\Delta t_{0}$ and the
	implicit MRF simulations at (b) $20\Delta t_{0}$ and
	(c) $25\Delta t_{0}$. The figure demonstrates that a timestep of
	$25\Delta t_{0}$ is too large to accurately capture the spanwise
	instabilities. Orange and purple denote the positive and negative values
	of $\omega^{*}_x$ respectively.}
	\label{fig:tc09-ladder}
\end{figure}

The flow visualisation shows the same sensitivity between $20$ and
$25\Delta t_{0}$ (\cref{fig:tc09-ladder}). At $\Delta t_{0}$, the wake
contains the two pairs of counter-rotating streamwise vortices $\omega_x$ of
mode B, lying in the braid regions between successive K\'arm\'an rollers.
These streamwise vortices remain unchanged up to a timestep of
$20\Delta t_{0}$. At $25\Delta t_{0}$, however, the streamwise vorticity
$\omega_x$ disappears, while the spanwise vortices $\omega_z$ remain visible.

\begin{figure}[pos=!htb]
	\centering
	\includegraphics{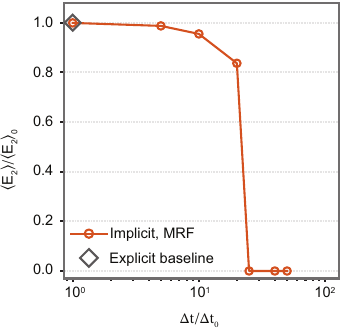}
	\caption{The time-averaged mode B energy $\langle E_2\rangle$, normalised by its value $\langle E_2\rangle_{0}$ for the explicit scheme at $\Delta t_{0}$, against timestep over the range $\Delta t_0$ to $50\Delta t_{0}$, for the MRF implicit scheme and the explicit baseline. All data correspond to simulations with $Re = 300$, $L_z = 1.8D$ and polynomial order $\mathcal{P} = 4$
frame. Each value is averaged over ten shedding cycles.}
	\label{fig:tc09-modeB}
\end{figure}

The mode B energy quantifies the decay of these vortices, and at $\Delta t_{0}$ the implicit scheme gives $\langle E_2\rangle$ within $0.1\%$ of the explicit value (\cref{fig:tc09-modeB}). From $\Delta t_{0}$ to $5\Delta t_{0}$, $10\Delta t_{0}$ and $20\Delta t_{0}$ the energy drops to $98.7$, $95.5$ and $83.7\%$ of its value at $\Delta t_{0}$ respectively. Between $20$ and $25\Delta t_{0}$ the fall is abrupt, to $0.02\%$. The fall in the mode B energy also manifest itself in the flow visualisation where the streamwise vortices disappears at $25\Delta t_0$ (\cref{fig:tc09-ladder}).  Further, in the wake the peak normalised streamwise vorticity, $\omega^{*}_x = \omega_x D/U_\infty$, is $6.00$, $5.77$ and $0.007$ at $\Delta t_{0}$, $20\Delta t_{0}$ and $25\Delta t_{0}$ respectively. Mode B is therefore captured up to $20\Delta t_{0}$ and decays at $25\Delta t_{0}$ (\cref{fig:tc09-modeB}), while the scheme remains stable up to $50\Delta t_{0}$. It is difficult to put forward an explanation of what causes the decay of mode B at $25\Delta t_{0}$ with the mechanisms that drive the growth of mode B being recently clarified \citep{aleksyukShortwavelengthThreedimensionalInstability2024}. It has been suggested
that disturbances in the flow instabilities are amplified within the braid regions
of the vortex street \citep{williamsonThreedimensionalWakeTransition1996,aleksyukShortwavelengthThreedimensionalInstability2024}. Further, transverse advection within the wake,
such as along the closed orbits identified by \citet{jethaniLocalOriginModeB2018}, transports the disturbances between the braid regions on either side of the cylinder,
causing additional growth in the disturbance \citep{aleksyukShortwavelengthThreedimensionalInstability2024}. Finally, viscous diffusion
spreads the disturbance spatially \citep{aleksyukShortwavelengthThreedimensionalInstability2024}. Therefore, it may be that the increase in timestep
is affecting theses mechanisms and ultimately suppressing the mode B. However, a comprehensive investigation into each mechanism is beyond the scope of this work. Overall, this test case
demonstrates that although the simulations could carry on up to
$50\Delta t_{0}$ without becoming unstable, for $\Delta t > 20\Delta t_{0}$
the timestep is too large to accurately capture the spanwise
instability.

\begin{figure}[pos=!htb]
	\centering
	\includegraphics{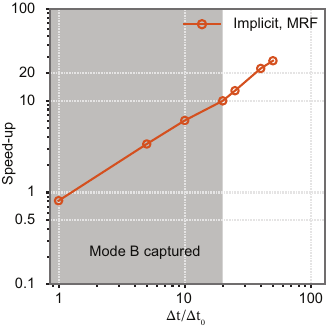}
    \caption{Wall-clock speed-up $S$ of the implicit scheme against $\Delta t/\Delta t_{0}$ for flow over 3D cylinder at $Re = 300$ with the spanwise lenght of $L_z = 1.8D$, using polynomial order $\mathcal{P} = 4$ and the MRF formulation.The grey area marks the time-step sizes where mode B is capture.}
	\label{fig:tc09-cost}
\end{figure}

Similar to the previous case (\cref{sec:tc05}), we have calculated the
speed-up $S$ (\cref{eq:speedup}) as the ratio of the wall-clock time for the
explicit scheme to the wall-clock time for the implicit scheme to complete one
shedding cycle in the simulation. At $\Delta t_{0}$ the implicit scheme runs at $0.81$ times the speed of the explicit baseline, which is due to the computational overhead of the implicit
formulation (\cref{fig:tc09-cost}). At timesteps of $5\Delta t_{0}$, $10\Delta t_{0}$ and $20\Delta t_{0}$ a shedding cycle completes $3.4$, $6.1$ and $9.9$ times faster than the explicit baseline.
This is the largest gain at which mode B is captured. Beyond it the gain
continues to rise, reaching $12.8$, $22.4$ and $27.1$ times at
$25\Delta t_{0}$, $40\Delta t_{0}$ and $50\Delta t_{0}$. Regardless, none of these coarser timesteps captures mode B, and the usable gain for this wake is about $10$ times at
$20\Delta t_{0}$.

\subsection{Plunging aerofoil}
\label{sec:tc07}

This section investigates the accuracy and performance of the proposed scheme
for a plunging aerofoil. Contrary to the previous cases where the frame motion has a constant acceleration, in this case the motion has time-dependent velocity and acceleration. The problem consists of a two-dimensional NACA0012 aerofoil undergoing a sinusoidal plunging motion in a uniform free-stream velocity $U_{\infty}$ \citep{gaoThreedimensionalTransitionForce2023}.
\begin{figure}[pos=!htb]
	\centering
	\includegraphics{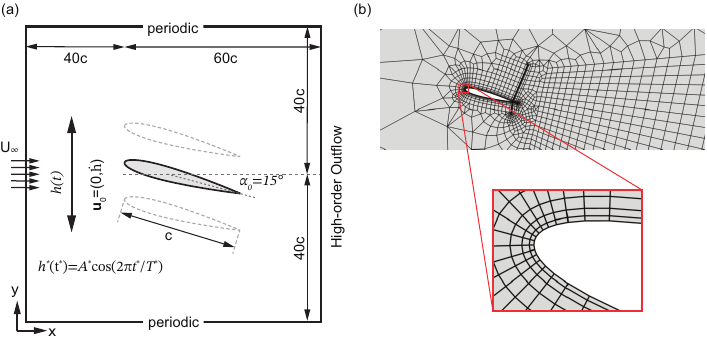}
	\caption{Plunging aerofoil's (a) computational domain and boundary
	conditions in the moving reference frame and (b) computational mesh. The
	aerofoil has chord $c$ and the domain spans $[-40c,60c]\times[-40c,40c]$.
	The free stream $U_{\infty}$ is imposed upstream, the aerofoil surface is no-slip,
	the cross-stream boundaries are periodic and a high-order outflow is applied
	downstream. The frame moves with the aerofoil
	at $\mathbf{u}_{0}=(0,\dot{h})$. The dashed grey outlines mark the extreme
	plunge positions. The mesh inset shows a zoom of the near-wall region.}
	\label{fig:tc07-schematic}
\end{figure}
As shown schematically in \cref{fig:tc07-schematic}, the aerofoil initially has a
post-stall angle of attack of $\alpha_{0}=15^{\circ}$ and moves vertically
according to the following motion profile:

\begin{equation}
	h^{*}(t^{*}) = \frac{1}{2} A^{*} \cos\!\left(\frac{2\pi t^{*}}{T^{*}}\right)
	\label{eq:tc07-plunge}
\end{equation}
where $h^{*}=h/c$ is the dimensionless vertical position, $A^{*}=A/c$ is
the dimensionless peak-to-peak amplitude, $c$ is the
aerofoil chord length and $t^{*}=U_{\infty}t/c$ and $T^{*}=U_{\infty}T/c$ are the dimensionless time and
motion period which are non-dimensionalised using the chord length and free-stream
velocity. The frame velocity and acceleration then become:

\begin{align}
\mathbf{u}_{0}^{*}&=\mathbf{u}_{0}/U_{\infty}=\left(0,\,-\frac{\pi A^{*}}{T^{*}}\sin\!\left(\frac{2\pi t^{*}}{T^{*}}\right)\right)\\
\dot{\mathbf{u}}_{0}^{*}&=\dot{\mathbf{u}}_{0}c/U_{\infty}^{2}=\left(0,\,-\frac{2\pi^{2}A^{*}}{T^{*2}}\cos\!\left(\frac{2\pi t^{*}}{T^{*}}\right)\right)
\end{align}

Simulations are conducted at the chord-based Reynolds number
$Re_{c}=U_{\infty}c/\nu=400$ with the plunging amplitude of $A^{*}=0.5$
\citep{gaoThreedimensionalTransitionForce2023}. The computational domain is tessellated using
$1437$ mixed quadrilateral and triangular high-order elements. A boundary layer
mesh is applied at the aerofoil surface with $7$ layers and a first-layer
thickness of $0.005c$ (\cref{fig:tc07-schematic}(b)). Simulations
are conducted using a polynomial order of $\mathcal{P}=4$ which is 
is the same as \citet{gaoThreedimensionalTransitionForce2023}.
However, we have conducted an independent convergence study over the range of
$\mathcal{P}=3$, $4$ and $5$ and observed the convergence for time-averaged
forces within $0.15\%$ at $\mathcal{P}=4$ (\cref{tab:tc07-porder}). Finally, the spectral
vanishing viscosity \citep{mouraSpatialEigenanalysisSpectral2020} is applied
with a damping coefficient of $0.1$ to stabilise the simulation.

\begin{table}[pos=!htb]
	\centering
	\caption{Time-averaged lift and drag coefficients for the plunging
	aerofoil at polynomial orders $\mathcal{P}=3$, $4$ and $5$, at $St_{p}=0.447$
	and $0.828$. All data use $Re_{c}=400$, $A^{*}=0.5$ and
	the explicit scheme, with the timestep scaled with the order. Coefficients
	are averaged over the last ten of the at least twenty plunging periods
	computed.}
	\label{tab:tc07-porder}
	\begin{tabular}{llrr}
		\hline
		$St_{p}$ & $\mathcal{P}$ & $\overline{C_{L}}$ & $\overline{C_{D}}$ \\
		\hline
		$0.447$ & $3$ & $2.3767$ & $0.5486$ \\
		        & $4$ & $2.3652$ & $0.5432$ \\
		        & $5$ & $2.3684$ & $0.5437$ \\
		\hline
		$0.828$ & $3$ & $1.3953$ & $-0.2101$ \\
		        & $4$ & $1.4199$ & $-0.1934$ \\
		        & $5$ & $1.4193$ & $-0.1935$ \\
		\hline
	\end{tabular}
\end{table}

\begin{figure}[pos=!htb]
	\centering
	\includegraphics{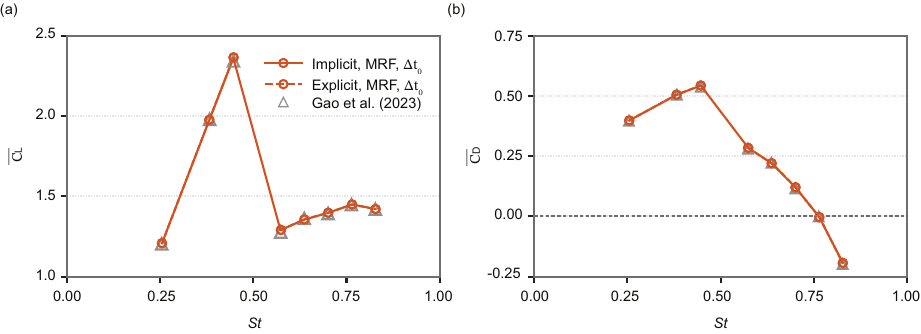}
	\caption{Variation of time-averaged (a) lift coefficient $\overline{C_{L}}$ and (b) drag
        coefficient $\overline{C_{D}}$ with plunge Strouhal number $St_{p}$ for plunging aerofoil at $Re_c=400$ using polynomial order $\mathcal{P}=4$. Dashed lines with circles: Explicit MRF, solid lines with circles: implicit MRF and triangle markers: \citet{gaoThreedimensionalTransitionForce2023}. The simulations are conducted for both explicit and implicit schemes at $\Delta t=\Delta t_{0}$. Coefficients are averaged over the last ten of the at least twenty plunging periods computed.}
	\label{fig:tc07-forces-stc}
\end{figure}

Simulations are conducted for eight plunging frequencies
$St_{p}=1/T^{*}=0.255$, $0.382$, $0.447$, $0.574$, $0.637$, $0.701$,
$0.765$ and $0.828$ \citep{gaoThreedimensionalTransitionForce2023}. Each case is run with both
explicit and implicit MRF formulations. For the explicit MRF we use the
reference timestep size $\Delta t_{0}$ that gives $\mathrm{CFL}=1$. For the
implicit MRF, timesteps of $\Delta t/\Delta t_{0}=1$, $10$, $20$, $40$, $60$
and $80$ are examined. Simulations are run for at least twenty plunging periods
and the lift and drag coefficients $C_{L}$ and $C_{D}$ are computed and
averaged over the last ten motion periods.

The time-averaged lift and drag of both explicit and implicit MRF schemes at
$\Delta t_{0}$ follow the reference values
\citep{gaoThreedimensionalTransitionForce2023} across the whole frequency range
(\cref{fig:tc07-forces-stc}). Both $\overline{C_{L}}$ and $\overline{C_{D}}$
rise with $St_{p}$ until $St_{p}=0.447$, which is followed by a sharp drop at
$St_{p}=0.574$, as also reported by \citet{gaoThreedimensionalTransitionForce2023}. From there, the lift
increases up to $St_{p}=0.765$, with a slight drop at $St_{p}=0.828$. The drag instead drops throughout and eventually changes sign between $St_{p}=0.701$ and $0.765$. Nevertheless, both lift and drag agree with reported values of \citet{gaoThreedimensionalTransitionForce2023} within $1\%$ at every
frequency. 

\begin{figure}[pos=!htb]
	\centering
	\includegraphics{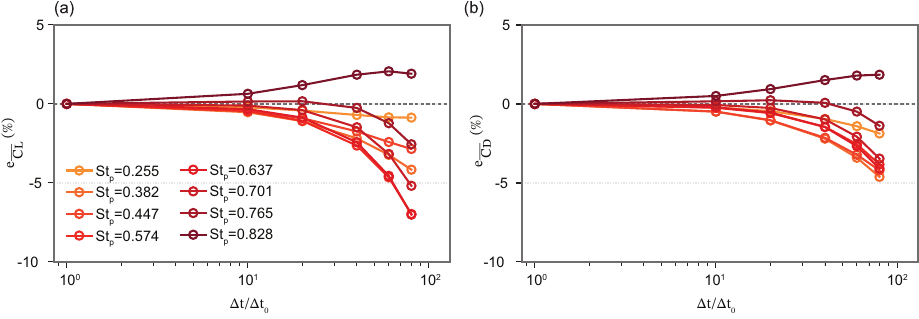}
    \caption{Relative error in the time-averaged lift and drag coefficients over the timestep size for plunging aerofoil at $Re_{c}=400$, $A^{*}=0.5$ and $\mathcal{P}=4$ (a) $e_{\overline{C_L}}=100\times(|\overline{C_L}-\overline{C_L}_{,\Delta t_0}|)/\overline{C_L}_{,\Delta t_0}$ (b)  $e_{\overline{C_D}}=100\times(|\overline{C_D}-\overline{C_D}_{,\Delta t_0}|)/\overline{C_D}_{,\Delta t_0}$. Coefficients are averaged over the last ten of the at least twenty plunging periods computed.}
	\label{fig:tc07-forces-dt}
\end{figure}

Using the implicit MRF, our simulations showed that the method is stable for
all timestep sizes across all plunging frequencies, and the runs were concluded
without blow-up. However, a stable simulation does not necessarily guarantee the
accuracy, especially when the timestep size becomes very large. In order to
assess the accuracy, the average lift and drag coefficients are computed for
each timestep size and plunging frequency, and their errors are calculated with
reference to the implicit MRF solution with $\Delta t_{0}$ that has been
validated already in \cref{fig:tc07-forces-stc}. The resulting errors are
summarised in \cref{fig:tc07-forces-dt}(a) and \cref{fig:tc07-forces-dt}(b) for
$\overline{C_{L}}$ and $\overline{C_{D}}$, respectively. The error for both force coefficients stays within approximately $1\%$ for all frequencies up to $20\Delta t_{0}$. It is worth highlighting that across the whole timestep range, the error in $\overline{C_{D}}$ remains within $5\%$ at all plunging frequencies, while the error in $\overline{C_{L}}$ exceeds $5\%$ only at the largest timestep, for $St_{p}=0.574$, $0.637$ and $0.701$.

\begin{figure}[pos=!htb]
	\centering
	\includegraphics{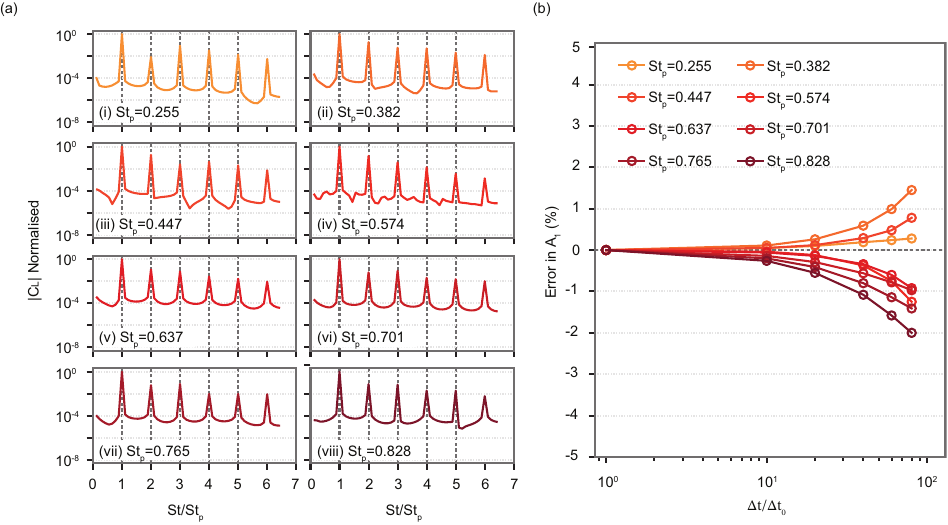}
	\caption{Lift spectra of the implicit scheme in the moving reference frame
	for the plunging aerofoil at $Re_{c}=400$ with plunging amplitude of $A^{*}=0.5$ and using polynomial order $\mathcal{P}=4$. (a) the power spectral density (PSD) of the
lift coefficient at $\Delta t=\Delta t_{0}$ against $St/St_{p}$. (b) The error in the amplitude of the dominant frequency, $A_{1}$, relative to its $\Delta t=\Delta t_{0}$ value, against
$\Delta t/\Delta t_{0}$. }
	\label{fig:tc07-psd}
\end{figure}

Additionally, the plunge frequency of each case dominates the lift spectrum
(\cref{fig:tc07-psd}(a)). Further, when $St=fc/U_{\infty}$ is normalised by $St_{p}$, where $f$ is the
frequency of the lift signal, the modes for each plunging frequency collapse onto peaks at
multiples of $St_{p}$. The accuracy of the lift spectrum is assessed using the error in the
amplitude of the dominant frequency, $A_{1}$, which remains within $2\%$ across
the full timestep range (\cref{fig:tc07-psd}(b)).

\begin{figure}[pos=!htb]
	\centering
	\includegraphics{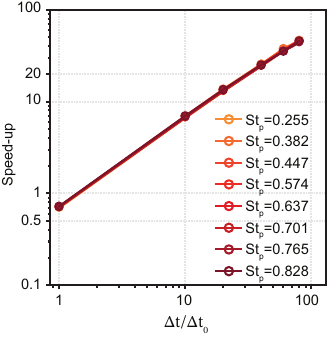}
	\caption{Wall-clock speed-up of the implicit scheme in the moving reference
	frame at various plunging frequency $St_p$ with respect to timestep size $\Delta t/\Delta t_{0}$ Each plunge Strouhal number is taken against its own explicit run.}
	\label{fig:tc07-cost}
\end{figure}

Finally, the computational efficiency of the implicit scheme for the plunging aerofoil
is assessed using the wall-clock speed-up, $S$ (\cref{eq:speedup}). \Cref{fig:tc07-cost} shows that the plunging frequency has minimal impact on
$S$. At the baseline timestep $\Delta t_{0}$ the speed-up $S$ is $0.71$, i.e.,
the implicit scheme is $1.41$ times slower than the explicit scheme. However,
as seen in previous cases, the significant increase in timestep offsets the
additional computational cost; by $10\Delta t_{0}$ the speed-up is $6.8$, by
$20\Delta t_{0}$ it is $13$ and by $80\Delta t_{0}$ it has reached $45$.
Overall, the implicit MRF scheme keeps both force coefficients within about
$1\%$ of the $\Delta t_{0}$ solution up to $20\Delta t_{0}$, where it runs
$13$ times faster than the explicit scheme, and within $5\%$ error up to
$60\Delta t_{0}$, where it runs $36$ times faster.

\begin{figure}[pos=!htb]
	\centering
    \includegraphics{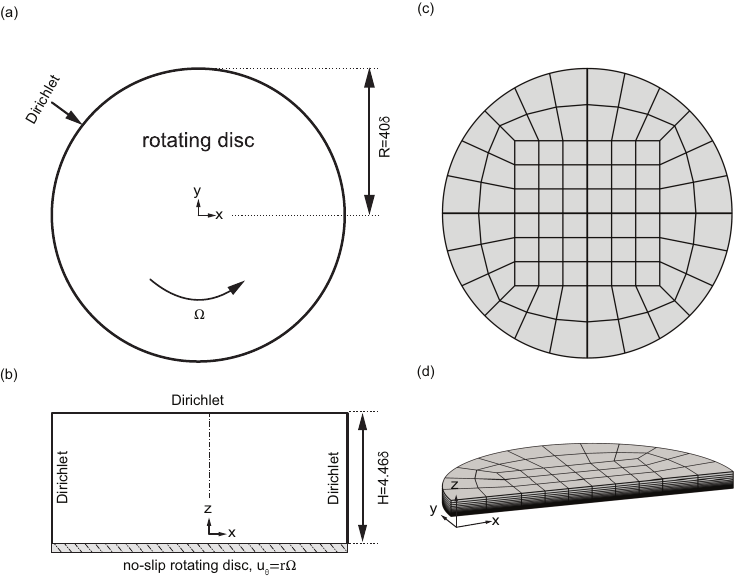}
	\caption{Schematic of the computational domain (a,b) and the mesh (c,d) for flow over a rotating disc at $Re=40$ in the moving reference frame using polynomial orders $\mathcal{P}=3$ to $7$. The disc has radius $R=40\delta$ and the domain has a height of $H=4.46\delta$. The surface is no-slip and Dirichlet conditions from the similarity solution are applied on the top and side boundaries. The frame rotates with the disc at $\boldsymbol{\Omega}_{0}=\Omega\mathbf{e}_{z}$.}
\label{fig:tc03-schematic}
\end{figure}

\subsection{Von K\'arm\'an viscous pump}
\label{sec:tc03}

So far the test cases have focused on translating motion. In this section we investigate 
the proposed implicit MRF method for pure rotation using the three-dimensional von K\'arm\'an viscous pump.
The problem considers an infinite disc rotating at a constant rotation rate $\Omega$. Using the MRF approach, the disc is attached to the frame and rotates with it, with linear and rotational velocities of $\mathbf{u}_{0}=\mathbf{0}$ and $\boldsymbol{\Omega}_{0}=\Omega\mathbf{e}_{z}$ where $\Omega=1$, as shown schematically in \cref{fig:tc03-schematic}(a,b).

No-slip at the wall causes a layer of fluid at the disc to move with it, with viscosity spreading
this motion through the fluid. The centrifugal force then drives this layer radially outwards,
with fluid drawn towards the disc in the axial direction to replace it. Under these conditions,
the flow becomes three-dimensional, axisymmetric and steady in time. The Von K\'arm\'an viscous pump has an analytical solution where the velocity components $(u_r,u_\theta,u_z)$ and pressure in cylindrical coordinates $(r,\theta, z)$ are expressed as functions of similarity variable $\eta$ as \citep{schlichtingBoundarylayerTheory2017}:
\begin{equation}
  u_r = r\Omega F(\eta), \qquad
  u_\theta = r\Omega G(\eta), \qquad
  u_z = \sqrt{\nu\Omega}\,H(\eta), \qquad
  p = p_0 + \nu\Omega\,P(\eta),
  \label{eq:tc03-trial}
\end{equation}
where $\eta = z/\delta$ and $\delta = \sqrt{\nu/\Omega}$ is the characteristic thickness of the layer of fluid set into rotation by the disc.
This leads to a system of ordinary differential equations as shown in \cref{eq:tc03-odes}, along with their boundary conditions \citep{schlichtingBoundarylayerTheory2017}:
\begin{subequations}\label{eq:tc03-odes}
  \begin{align}
    2F + H' &= 0, \label{eq:tc03-cont}\\
    F^{2} + F'H - G^{2} - F'' &= 0, \label{eq:tc03-r}\\
    2FG + HG' - G'' &= 0, \label{eq:tc03-theta}\\
    P' + HH' - H'' &= 0, \label{eq:tc03-z}\\
    F(0) = 0, \quad G(0) &= 1, \quad H(0) = 0, \quad P(0) = 0,\quad 
    F,\,G \to 0 \ (\eta\to\infty). \label{eq:tc03-bcs}
  \end{align}
\end{subequations}
Importantly, the advection terms for this case are non-zero \citep{schlichtingBoundarylayerTheory2017},
providing a suitable test with analytical solution for testing the performance of the implicit scheme. It should be stressed that while the ordinary differential equations of \cref{eq:tc03-odes} are used to derive the analytical solution, the explicit and implicit schemes solve the full Navier--Stokes equations in the moving reference frame, \cref{eq:ns-mrf}, and are then compared against the analytical solution.

The schematic and mesh for this case are shown in \cref{fig:tc03-schematic}, where the top and side boundaries use Dirichlet conditions taken from \cref{eq:tc03-trial},
and the disc is set as a no-slip wall rotating with the frame, as in \citet{appelquistSimulatingLaminarVon2014}. The mesh contains 84 quadrilateral elements in the $x\text{--}y$ plane and is extruded into $16$ layers with a first-layer height of $0.08\delta$ and a expansion ratio of $1.15$. The polynomial expansion used to approximate the solution in each element
is varied from $\mathcal{P} = 3$ to $\mathcal{P}=7$. The set-up is similar to that of \citet{appelquistSimulatingLaminarVon2014}, but with $Re = \Omega R\delta/\nu = R/\delta = 40$, where $R$ is the domain radius (\cref{fig:tc03-schematic}). Each simulation here is run for twenty rotations to assess stability over long physical times. It is worth noting that \citet{appelquistSimulatingLaminarVon2014} solved the problem over only one rotation as their focus was on the robustness of the numerical method. Therefore, over our extended simulation period, small disturbances could be amplified and affect the agreement with the analytical solution, so $Re=40$ keeps the flow below the onset of physical disturbances which starts at $Re\approx49$ \citep{malikInstabilityTransitionRotating1981}.

\begin{figure}[pos=!htb]
	\centering
	\includegraphics{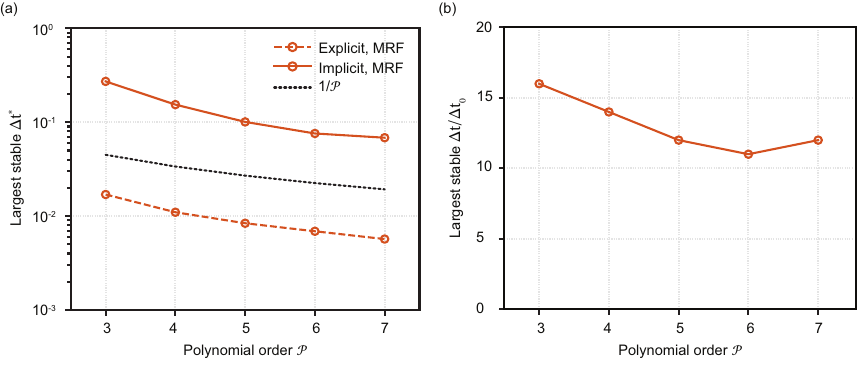}
	\caption{(a) Largest stable timestep, $\Delta t^{*}=\Omega\,\Delta t$, against polynomial order $\mathcal{P}$ for flow over a rotating disc at $Re=40$ in the moving reference frame. Solid line with circle markers: implicit scheme; dashed line with circle markers: explicit scheme using $\Delta t_{0}$. The dotted line is the reference $1/\mathcal{P}$. (b) Ratio of the implicit to the explicit largest stable timestep, $\Delta t/\Delta t_{0}$.}
	\label{fig:tc03-stability-h84}
\end{figure}

The maximum implicit and explicit timesteps for each $\mathcal{P}$ are shown in \cref{fig:tc03-stability-h84}(a), with the increase in timestep
for the implicit scheme shown in \cref{fig:tc03-stability-h84}(b). For all $\mathcal{P}$ considered, the implicit timestep is an order of magnitude larger than
the explicit timestep, with a gain of $11$ to $16$. Notably, the implicit limit falls more steeply for $\mathcal{P}\leq 4$, before
the timestep gain settles at $11$ to $12$ for $\mathcal{P}\geq 5$. The implicit timestep was tested at integer multiples of $\Delta t_{0}$, and so for $\mathcal{P}\geq 5$ the
change in gain across $\mathcal{P}$ is within the $\Delta t_{0}$ which could explain the change of gain at $\mathcal{P}=7$.

We notice the reduction in timestep size as the polynomial order increases (\cref{fig:tc03-stability-h84}(a)). As the pseudoforce is the only term handled explicitly in the implicit scheme (\cref{eq:velocity-adr-strong}), it is the leading candidate for the implicit stability restriction. To examine how the explicit treatment of the pseudoforce term affects the timestep size, we note that the timestep restriction imposed 
by an external force $\mathbf{f}$ in the Navier--Stokes equations can be estimated as $\Delta t_{f} \propto \sqrt{\Delta x/|\mathbf{f}|}$ 
\citep{gingoldSmoothedParticleHydrodynamics1977,brackbill1992continuum,kang2000boundary}. Therefore, we can replace $\mathbf{f}$ with 
the pseudoforce term $\mathbf{f}=\boldsymbol{\Omega}_0 \times \mathbf{u}$ (\cref{eq:velocity-adr-strong}) and estimate $\Delta x$ with a representative minimum mesh spacing $h^{e}/(c_{\lambda}\mathcal{P}^{2})$ in a spectral/hp discretisation (see \cref{eq:cfl} for CFL) \citep{karniadakisSpectralHpElement2005}. Consequently, the timestep restriction becomes
\begin{equation}
\Delta t_{f} \propto \sqrt{h^{e}/(c_{\lambda}\mathcal{P}^{2}|\mathbf{f}|)}
\label{eq:dt-force0}
\end{equation}
\Cref{eq:dt-force0} can be further simplified by estimating $\mathbf{u}$ as $\mathbf{u}\simeq \boldsymbol{\Omega}_0 \times \mathbf{r}$, where $\mathbf{r}=r\mathbf{e}_{r}$ is the radial position vector, in the pseudoforce term as follows
\begin{equation*}
    \mathbf{f} = \boldsymbol{\Omega}_{0}\times\mathbf{u} \simeq \boldsymbol{\Omega}_{0}\times\left(\boldsymbol{\Omega}_{0}\times\mathbf{r}\right)
	= \left(\boldsymbol{\Omega}_{0}\cdot\mathbf{r}\right)\boldsymbol{\Omega}_{0}
	- \left(\boldsymbol{\Omega}_{0}\cdot\boldsymbol{\Omega}_{0}\right)\mathbf{r}
	= -\Omega^{2}\,\mathbf{r},
\end{equation*}
Therefore, $|\mathbf{f}| = \Omega^{2}r$ which leads to the final form for the timestep restriction as
\begin{equation}
    \Delta t_{f} \propto \frac{\sqrt{h^{e}/r}}{\mathcal{P}}\frac{1}{\Omega}=\frac{C(h^e, r)}{\mathcal{P}\,\Omega}
\label{eq:dt-force}
\end{equation}

\Cref{eq:dt-force} indicates that the timestep restriction for the implicit scheme is inversely proportional to both $\mathcal{P}$ and $\Omega$. The same trend is captured by the numerical schemes as is evident in \cref{fig:tc03-stability-h84}(a), where the alignment with $1/\mathcal{P}$ is better for larger polynomial orders.

\begin{figure}[pos=!htb]
	\centering
    \includegraphics{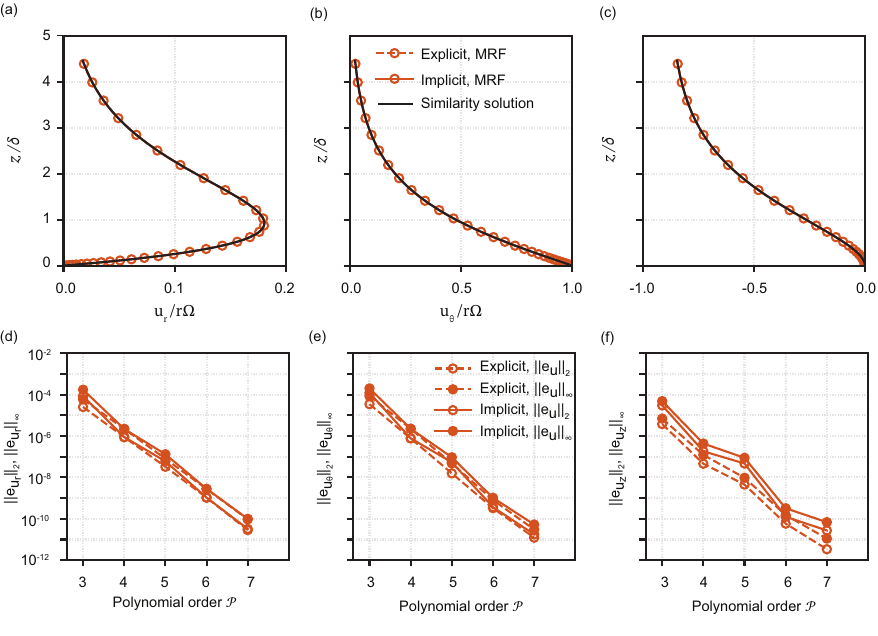}
	\caption{Velocity profiles for explicit and implicit timestepping in the moving reference frame against the similarity solution for (a) radial velocity $u_r$, (b) tangential velocity $u_\theta$ and (c) axial velocity $u_z$ at the final time $t=40\pi/\Omega$ at $r=20\delta$, $\theta=0$, using polynomial order $\mathcal{P}=7$. $L^{2}$ and $L^{\infty}$ norms of the velocity error, $\|{e}_u\|_{2}$ and $\|{e}_u\|_{\infty}$, plotted against polynomial order for (d) $u_r$, (e) $u_\theta$ and (f) $u_z$. Dashed lines: explicit scheme; solid lines: implicit scheme; black solid line in (a--c): similarity solution; hollow markers: $\|{e}_u\|_{2}$; filled markers: $\|{e}_u\|_{\infty}$. Each scheme uses its largest stable timestep.}
	\label{fig:tc03-profiles-h84}
\end{figure}

Regarding solver accuracy, both the explicit and the implicit schemes show excellent agreement with the similarity solution at their respective maximum timesteps for all $\mathcal{P}$ considered (\cref{fig:tc03-profiles-h84}).
The error is computed against the similarity solution of \cref{eq:tc03-trial} as ${e}_u=u-u_{\text{analytical}}$ for each velocity component $u_r$, $u_\theta$ and $u_z$ along the line $r=20\delta$, $\theta=0$ at the final time, $t=40\pi/\Omega$, with its $L^{2}$ and $L^{\infty}$ norms plotted in \cref{fig:tc03-profiles-h84}(d--f).
As expected for the spectral/hp element discretisation, both norms decay exponentially from $\mathcal{P}=3$ to $7$.
The norms for the implicit scheme are generally higher than those of the explicit scheme at their respective maximum timesteps, but remain within approximately an order of magnitude.
For a steady solution, it may be expected that the error is insensitive to timestep changes. However, both \citet{dongUnconditionallyStableRotational2010} and \citet{wustenbergImplicitTimesteppingScaleresolved2025} observed similar behaviour for the implicit scheme in the stationary frame,
with \citet{dongUnconditionallyStableRotational2010} suggesting these errors are primarily due to spatial discretisation. Regardless, the error for the implicit scheme is very small with regard to the analytical solution and exhibits the exponential convergence expected for spectral/hp element methods. It should also be highlighted that while the error analysis is conducted for the velocity profiles at $r=20\delta$ and $\theta=0$, we have examined other locations extensively and observe the very same behaviour but for the sake of conciseness those results are not shown here.

\subsection{Flow over a rotating cylinder}
\label{sec:tc06}

\begin{figure}[pos=!htb]
	\centering
	\includegraphics{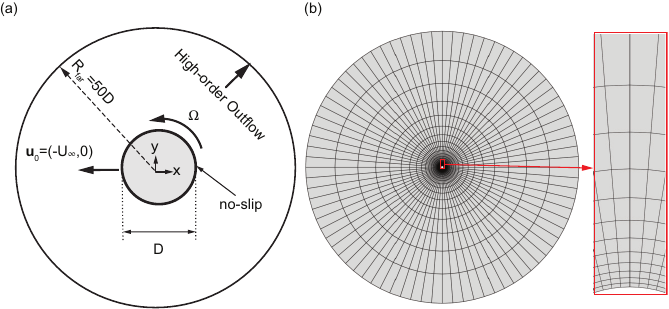}
	\caption{Rotating cylinder's (a) computational domain and boundary
	conditions in the moving reference frame and (b) computational mesh. The
	cylinder has diameter $D$ and the far-field boundary sits at
	$R_{\mathrm{far}}=50D$. The cylinder surface is no-slip and a high-order outflow
	is applied around the far-field boundary. The frame translates at $\mathbf{u}_{0}=(-U_\infty,0)$
	and rotates at $\boldsymbol{\Omega}_{0}=\Omega\mathbf{e}_{z}$. The mesh
	inset shows a zoom of the near-wall region.}
	\label{fig:tc06-schematic}
\end{figure}

This case allows us to examine the proposed implicit MRF
scheme for problems that involve both translation and rotation
simultaneously. The problem is the flow past a rotating circular cylinder at
$Re = U_\infty D/\nu = 100$ and rotation rates $\alpha = \Omega R/U_\infty = 0.5$, $1.0$, $1.5$ and $2.5$, where $R=D/2$ is the cylinder radius and $\Omega$ its angular velocity, as in
\citet{kangLaminarFlowRotating1999}. Using the MRF approach, the cylinder is attached
to the frame, and translates and rotates with it, with linear and rotational
velocities of $\mathbf{u}_{0}=(-U_\infty,0)$ and $\boldsymbol{\Omega}_{0} = \Omega\mathbf{e}_{z}$, as
shown schematically in \cref{fig:tc06-schematic}(a).
Following \citet{kangLaminarFlowRotating1999}, we have considered a circular computational domain of radius $R_{\mathrm{far}} = 50D$ concentric with the cylinder. The computational domain is discretised using $80$ equal-sized elements along the cylinder circumference and $28$ elements along the domain radius. The initial element height at the cylinder surface is $0.018D$, expanding gradually to the far field boundary, leading to $2240$ quadrilateral elements in total (\cref{fig:tc06-schematic}(b)). Furthermore, simulations are conducted using polynomial order $\mathcal{P} = 4$ which was selected using a convergence study on time-averaged lift and drag coefficients as well as the predicted Strouhal number as summarised in \cref{tab:tc06-pconv}. Each implicit run starts from the explicit solution at  $t^{*} = tU_\infty/D = 200$, and is considered stable if it reaches $t^{*} = 400$.
The largest timestep at which the explicit scheme is stable, $\Delta t_{0}$, is $9.21\times10^{-4}$, $3.07\times10^{-4}$, $2.25\times10^{-4}$ and $1.11\times10^{-4}$ at $\alpha = 0.5$, $1.0$, $1.5$ and $2.5$, respectively. Finally, for validating and assessing the accuracy of the proposed
scheme we have computed the Strouhal number and the time-averaged lift and drag coefficients for $\alpha = 1.0$ and compared the results with \citet{kangLaminarFlowRotating1999} as will be discussed next. All averages are conducted over $t^{*}=250$ to $400$.

\begin{table}[pos=!htb]
	\centering
	\caption{Strouhal number and time-averaged drag and lift coefficients at
	each polynomial order for the
	rotating cylinder at $Re=100$ and $\alpha=1.0$ in the moving reference frame.}
	\label{tab:tc06-pconv}
	\begin{tabular}{lrr|rr|rr}
        $\mathcal{P}$ & $St$ & error &  $\overline{C_D}$ & error & $\overline{C_L}$ & error  \\
		\hline
        $3$ & $0.1666$ & $1.34\%$ & $1.2102$ & $9.9\%$  & $-2.5418$ & $2.14\%$ \\
        $4$ & $0.1642$ & $0.12\%$ & $1.1075$ & $0.57\%$ & $-2.4897$ & $0.044\%$ \\
        $5$ & $0.1644$ & ref.     & $1.1012$ & ref.     & $-2.4886$ & ref. \\
		\hline
	\end{tabular}
\end{table}

\begin{figure}[pos=!htb]
	\centering
	\includegraphics{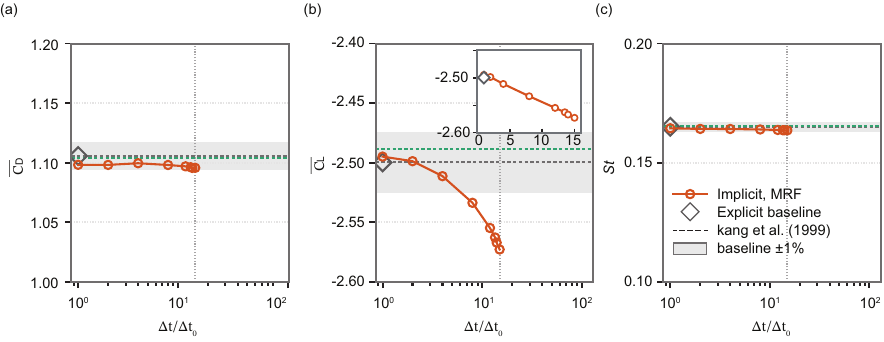}
	\caption{Variation of predicted force coefficients and Strouhal number with
	timestep size for flow over a rotating cylinder at $Re = 100$ and $\alpha = 1.0$
	using polynomial order $\mathcal{P} = 4$. (a) Time-averaged drag coefficient
	$\overline{C_D}$, (b) time-averaged lift coefficient $\overline{C_L}$ and
	(c) Strouhal number $St$. The inset in (b) shows the same data on a linear
	scale. $\overline{C_D}$, $\overline{C_L}$ and $St$ are averaged over
	$t^{*}\in[250,400]$. Solid line with circle markers: implicit MRF scheme;
	diamond marker and grey dotted line: explicit baseline at
	$\Delta t = \Delta t_{0} = 3.07\times10^{-4}$; green dotted line:
	\citet{kangLaminarFlowRotating1999}. The shaded band is $\pm1\%$ of the
	explicit baseline, and the dotted vertical line marks the largest stable
	timestep of the implicit scheme.}
	\label{fig:tc06-accuracy}
\end{figure}

For $\alpha = 1.0$, the explicit scheme becomes unstable above
$\Delta t_{0} = 3.07\times10^{-4}$, at which the CFL number is $0.078$. At this
timestep, both explicit and implicit schemes reproduce the Strouhal number,
$\overline{C_D}$ and $\overline{C_L}$ within $0.5\%$ of
\citet{kangLaminarFlowRotating1999} as shown in \cref{fig:tc06-accuracy}.
Utilising the implicit scheme, the simulation can be completed using
$15\Delta t_{0}$, which corresponds to a CFL number of $1.15$. 
Through this range of timesteps the drag coefficient and Strouhal number 
both remain relatively steady, with a slight tendency to decrease, but
remaining within approximately $1\%$ of the reference and
explicit baseline values (\cref{fig:tc06-accuracy}(a,c)). The lift coefficient
is however more sensitive to timestep increases, decreasing approximately linearly
as $0.22\%$ per $\Delta t_{0}$ (\cref{fig:tc06-accuracy}(b)). Ultimately, this leads to the mean lift ($\overline{C_L}$) departing by $2.9\%$ from the explicit baseline at $15\Delta t_{0}$
(\cref{fig:tc06-accuracy}(b)).

\begin{figure}[pos=!htb]
	\centering
	\includegraphics{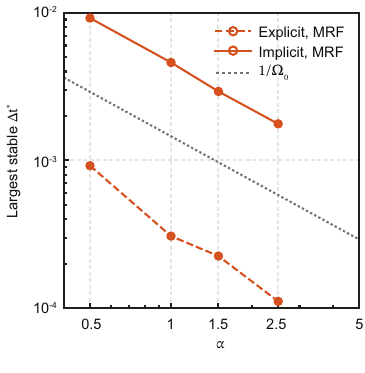}
	\caption{Largest stable timestep, $\Delta t^{*}=\Delta t\,U_\infty/D$, against rotation rate $\alpha$ for flow over a
	rotating cylinder at $Re = 100$ using polynomial order $\mathcal{P} = 4$.
	Solid line with circle markers: implicit MRF scheme; dashed line with circle
	markers: explicit MRF scheme, $\Delta t_{0}$. The grey dotted line is the
	reference $1/\Omega$.}
	\label{fig:tc06-ceiling}
\end{figure}

\begin{figure}[pos=!htb]
	\centering
	\includegraphics{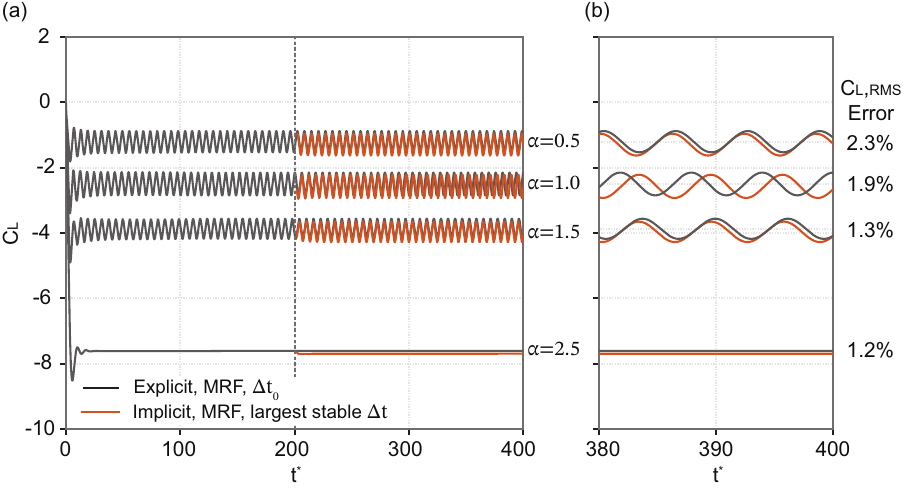}
	\caption{Lift coefficient against time for flow over a rotating cylinder at
	$Re = 100$ using polynomial order $\mathcal{P} = 4$, for rotation rates
	$\alpha = \Omega R/U_\infty$ of $0.5$, $1.0$, $1.5$ and $2.5$. (a) The whole
	time series and (b) $t^{*}\in[380,400]$. Grey lines: explicit MRF scheme at
	$\Delta t_{0}$; orange lines: implicit MRF scheme at the largest stable
	timestep; the dashed vertical line marks $t^{*} = 200$, where the implicit
	runs start from the explicit solution. The error in $C_{L,\mathrm{RMS}}$ of
	the implicit scheme, averaged over $t^{*}\in[250,400]$, is labelled in (b)
	for $\alpha = 0.5$, $1.0$ and $1.5$. As it does not shed, the error for
	$\alpha = 2.5$ is the error in $\overline{C_L}$.}
	\label{fig:tc06-history}
\end{figure}

Our simulations indicated that as $\alpha$ increases the maximum stable timestep decreases for both the explicit and implicit schemes. In fact, for $\alpha = 0.5$, $1.0$, $1.5$ and $2.5$, the maximum implicit timesteps are $9.2\times10^{-3}$, $4.6\times10^{-3}$, $2.9\times10^{-3}$ and $1.8\times10^{-3}$, which correspond to $10\Delta t_{0}$, $15\Delta t_{0}$, $13\Delta t_{0}$ and $16\Delta t_{0}$ at each rotation rate, respectively (\cref{fig:tc06-ceiling}). Plotting the maximum timestep against the rotation rate $\alpha$ shows that this maximum timestep is inversely proportional to the frame's rotational velocity $\Omega$ (\cref{fig:tc06-ceiling}).
This is consistent with the timestep restriction imposed by the explicit treatment of the pseudoforce discussed in previous section (\cref{eq:dt-force}, \cref{sec:tc03}), where we showed $\Delta t_f\propto 1/\Omega$ for a constant polynomial order. The limit for the explicit scheme, on the other hand,
is $\Delta t_{0} = \min(\Delta t_{\mathrm{CFL}}, \Delta t_{f})$, where $\Delta t_{\mathrm{CFL}}$ is the maximum timestep imposed by the explicit treatment of the advection term, which explains why the explicit scheme does not follow $1/\Omega$ strictly in \cref{fig:tc06-ceiling}.

\begin{figure}[pos=!htb]
	\centering
	\includegraphics{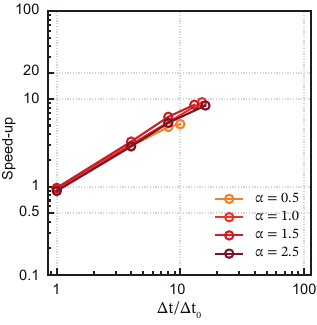}
	\caption{Wall-clock speed-up of the implicit scheme in the moving reference
	frame at rotation rates $\alpha = 0.5$, $1.0$, $1.5$ and $2.5$ with respect to
	timestep size $\Delta t/\Delta t_{0}$. Each rotation rate is taken against its
	own explicit run.}
	\label{fig:tc06-cost}
\end{figure}

For further quantitative assessment of the scheme accuracy, the lift series for the explicit scheme at $\Delta t_{0}$ and the implicit scheme at its maximum timestep are shown for
$\alpha = 0.5$, $1.0$, $1.5$ and $2.5$ in \cref{fig:tc06-history}(a), with \cref{fig:tc06-history}(b) showing a zoomed view over $t^{*} = 380$ to $400$.
Immediately apparent is the phase shift for $\alpha = 1.0$, which occurs because the shedding period is $0.9\%$ larger
at $15\Delta t_{0}$ compared to $\Delta t_{0}$, leading to a phase shift of about $3.2^{\circ}$ per shedding cycle; the increase in shedding period is consistent with the Strouhal number
decreasing by $0.9\%$ from $\Delta t_{0}$ to $15\Delta t_{0}$ as in \cref{fig:tc06-accuracy}(c). This phase shift is present to a lesser extent for
$\alpha = 0.5$ and $1.5$, with the shedding period decreasing by $0.17\%$ and $0.23\%$, respectively, for the implicit scheme at the largest timestep, corresponding to drifts of $0.61^{\circ}$ and $0.83^{\circ}$ per shedding cycle. \Cref{fig:tc06-history}(b) also records the error in $C_{L,\mathrm{RMS}}$ for $\alpha = 0.5$, $1.0$ and $1.5$. It is evident from the figure that the accuracy at the maximum timestep is better
for larger $\alpha$, with the error remaining within $2.5\%$ for all cases. It is worth highlighting that $\alpha = 2.5$ does not experience shedding and its error of $1.2\%$ corresponds to the average lift coefficient $\overline{C_L}$ rather than $C_{L,\mathrm{RMS}}$. We would like to stress that the test case is run for an extremely extended physical time and these errors, especially the phase shift, would be minimal, if present at all, for practical applications targeted at industrial scales.

Finally, the computational efficiency of the implicit scheme for the rotating
cylinder is assessed using the wall-clock speed-up, $S$ (\cref{eq:speedup}).
\Cref{fig:tc06-cost} shows that the rotation rate has only a modest effect on
the speed-up. At the baseline timestep $\Delta t_{0}$ the speed-up $S$ is $0.90$ to
$0.98$, i.e., the implicit scheme is $1.02$ to $1.11$ times slower than the
explicit scheme. However, as seen in previous cases, the significant increase
in timestep offsets the additional computational cost; by $4\Delta t_{0}$ the
speed-up is about $3$, by $8\Delta t_{0}$ it is about $4.8$ to $6.3$, and at the
largest stable timestep it reaches $5.2$ for $\alpha=0.5$ while ranging from $8.5$ to $9.2$ for the other rotation rates. Overall, the implicit MRF scheme remains stable up to $10\Delta t_{0}$
to $16\Delta t_{0}$ across the four rotation rates, with the error in $C_{L,\mathrm{RMS}}$ remaining within $2.5\%$ of the explicit solution. 

\subsection{Pitching flat plate}
\label{sec:tc10}
\begin{figure}[pos=!htb]
	\centering
    \includegraphics{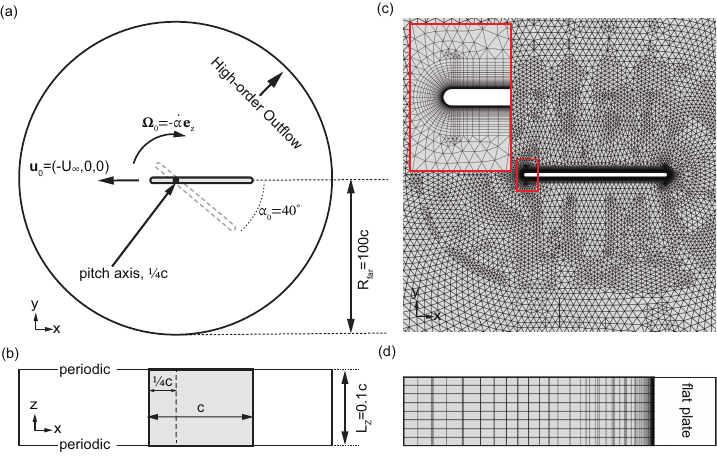}
    \caption{Schematic of the computational domain (a,b) and the mesh (c,d) for flow over a pitching flat plate at $Re=10^{4}$ in the moving reference frame using polynomial order $\mathcal{P}=4$. The plate has chord $c$ and the domain has a radius of $100c$ and a span of $L_z = 0.1c$. The plate surface is no-slip, the spanwise ends are periodic and a high-order outflow is applied throughout the far-field boundary. The frame moves with the plate at $\mathbf{u}_{0}=\left(-U_\infty,0,0\right)$ and rotates at $\boldsymbol{\Omega}_{0}=-\dot{\alpha}\,\mathbf{e}_{z}$. The mesh inset shows a zoom of the near-wall region.}
\label{fig:tc10-schematic}
\end{figure}

For the final test case we consider the 3D simulation of a pitching flat plate at $Re=U_\infty c/\nu=10^{4}$, with the moving reference frame attached to it, translating at the free-stream velocity, $\mathbf{u}_{0}=(-U_\infty,0,0)$, and rotating with the plate's pitching rate, $\boldsymbol{\Omega}_{0}=-\dot{\alpha}\,\mathbf{e}_{z}$, as shown in \cref{fig:tc10-schematic}(a). The computational domain is circular in the $x\text{--}y$ plane and extruded in the spanwise direction by 10\% of the chord, $L_z=0.1c$. The boundary conditions are a no-slip condition at the plate surface, a high-order outflow condition on the far-field boundary, and periodic conditions on the spanwise boundaries (\cref{fig:tc10-schematic}(a,b)). This final test case therefore combines a moving reference frame under both translation and rotation with a three-dimensional flow at a much higher $Re$ than in the previous cases. 

The mesh for this case is shown in \cref{fig:tc10-schematic}(c,d), where a high-order structured boundary layer \citep{greenNekMeshOpensourceHighorder2024} with first-layer height of $1.0\times10^{-4}c$ and a grading ratio of $1.1$ is used at the plate surface. Away from the plate, the mesh transitions into an unstructured, triangular-dominant mesh, giving approximately 29,000 triangular and 6,600 quadrilateral elements in the $x\text{--}y$ plane. In the spanwise direction the mesh is discretised into eight layers, leading to approximately 290,000 three-dimensional elements in total, which, with a polynomial expansion of order $\mathcal{P}=4$, gives about twenty-four million local degrees of freedom per flow variable. Finally, spectral vanishing viscosity \citep{mouraSpatialEigenanalysisSpectral2020} is applied with a damping coefficient of $0.3$ to stabilise the simulation.

The plate rotates through $40^\circ$ about its pitching axis at the quarter-chord, $c/4$, before returning to $0^{\circ}$ (\cref{fig:tc10-schematic}(a)). The plate follows a smoothed pitch, hold and return motion \citep{garmannNumericalInvestigationTransitional2011}, with the variation in angle of attack given as
\begin{equation}
  \alpha(t^{*}) = \frac{\dot{\alpha}^{*}_{0}}{2a}
  \ln\!\left[\frac{\cosh\big(a(t^{*}-t^{*}_{1})\big)\,\cosh\big(a(t^{*}-t^{*}_{4})\big)}
                  {\cosh\big(a(t^{*}-t^{*}_{2})\big)\,\cosh\big(a(t^{*}-t^{*}_{3})\big)}\right],
  \label{eq:tc10-alpha}
\end{equation}
where $t^{*}=U_{\infty}t/c$ is the dimensionless time, $\dot{\alpha}^{*}_{0}=\dot{\alpha}_{0}c/U_{\infty}=0.4$ is the dimensionless pitch rate and $a=100$ is a constant that controls the smoothing of the motion profile. The dimensionless constant $t^{*}_{1}=0.25$ is the time prior to pitch-up, with the other constants defined as
$t^{*}_{2}=t^{*}_{1}+\alpha_{\max}/\dot{\alpha}^{*}_{0}$, $t^{*}_{3}=t^{*}_{2}+0.05$ and
$t^{*}_{4}=t^{*}_{3}+\alpha_{\max}/\dot{\alpha}^{*}_{0}$, where $\alpha_{\max}=40^{\circ}\pi/180^\circ$ is the maximum angle and $0.05$ is the hold time at $\alpha_{\max}$ for the unsmoothed motion (i.e., $a\to\infty$).
The pitching rate is then
\begin{equation}
  \dot{\alpha}^{*}(t^{*}) = \frac{\dot{\alpha}^{*}_{0}}{2}\Big[\tanh\big(a(t^{*}-t^{*}_{1})\big)
  -\tanh\big(a(t^{*}-t^{*}_{2})\big)-\tanh\big(a(t^{*}-t^{*}_{3})\big)
  +\tanh\big(a(t^{*}-t^{*}_{4})\big)\Big],
  \label{eq:tc10-alphadot}
\end{equation}
which defines the angular velocity of the moving reference frame, $\boldsymbol{\Omega}_{0}=-\dot{\alpha}\,\mathbf{e}_{z}$ (\cref{fig:tc10-schematic}(a)).
Each simulation is run for one pitch, hold and return cycle, as in \citet{garmannNumericalInvestigationTransitional2011}, with the explicit scheme at $\Delta t_{0}$ and the implicit scheme at $10\Delta t_{0}$ and $20\Delta t_{0}$.

\begin{figure}[pos=!htb]
	\centering
	\includegraphics{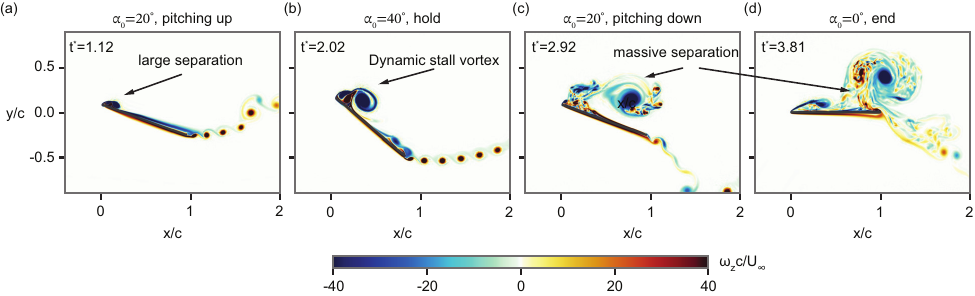}
    \caption{Instantaneous spanwise-averaged, normalised z-vorticity, $\omega_z c/U_\infty$, for the explicit scheme at $\Delta t_{0}$, $Re=10^{4}$, $\mathcal{P}=4$ and $L_z=0.1c$, at selected instants (a) $\alpha=20^{\circ}$ (pitching up), (b) $\alpha=40^{\circ}$ (hold), (c) $\alpha=20^{\circ}$ (pitching down) and (d) $\alpha=0^{\circ}$ (end of motion). The dimensionless time, $t^{*}$, is also shown in each panel.}
\label{fig:tc10-wz}
\end{figure}

\begin{figure}[pos=!htb]
	\centering
	\includegraphics{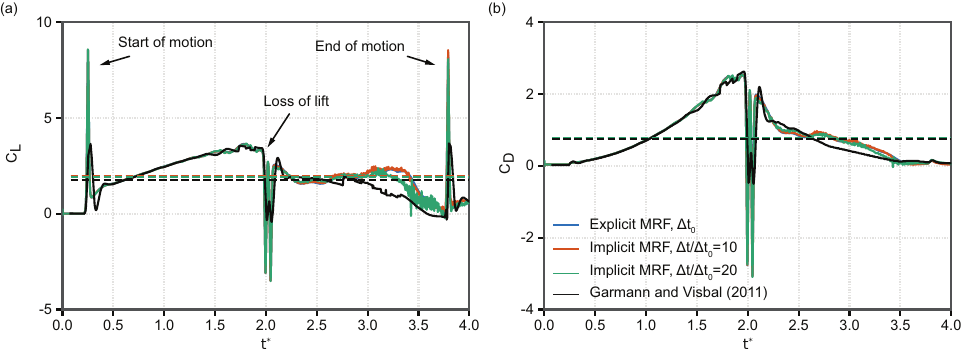}
    \caption{Instantaneous (a) lift coefficient, $C_L$, and (b) drag coefficient, $C_D$, against dimensionless time, $t^{*}$, over the pitch, hold and return motion of a flat plate at $Re=10^{4}$, using $\mathcal{P}=4$ and $L_z=0.1c$. Black line: \citet{garmannNumericalInvestigationTransitional2011}; blue line: explicit scheme, $\Delta t_{0}$; vermilion line: implicit scheme, $10\Delta t_{0}$; bluish-green line: implicit scheme, $20\Delta t_{0}$. Dashed lines: time-average over the pitching motion.}
\label{fig:tc10-forces}
\end{figure}

\begin{figure}[pos=!htb]
	\centering
	\includegraphics{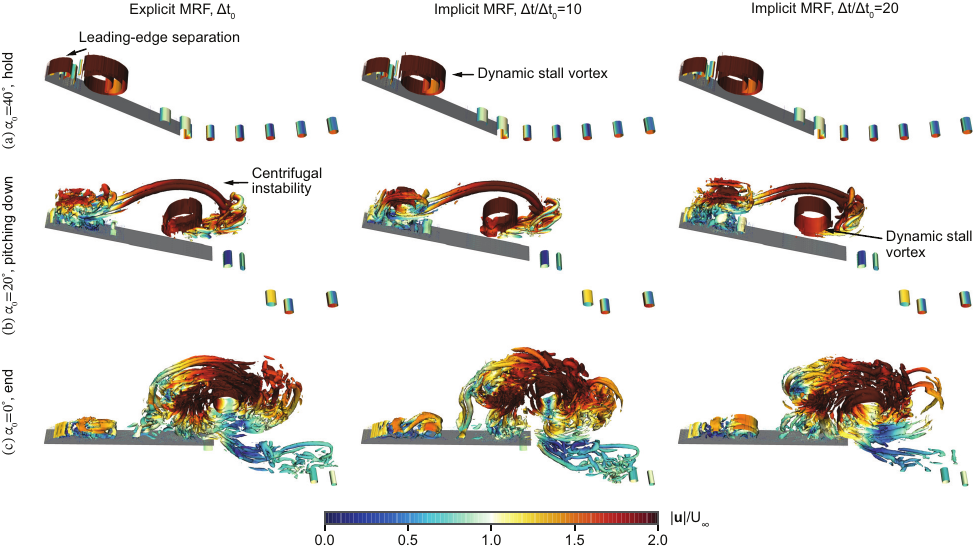}
	\caption{Instantaneous isosurfaces of the Q-criterion, $Q=50$, coloured by velocity magnitude, $|\mathbf{u}|/U_\infty$, for $Re=10^{4}$, $\mathcal{P}=4$ and $L_z=0.1c$, at selected instants (a) $\alpha=40^{\circ}$ (hold), (b) $\alpha=20^{\circ}$ (pitching down) and (c) $\alpha=0^{\circ}$ (end of motion). Shown for (i) the explicit scheme at $\Delta t_{0}$, (ii) the implicit scheme at $10\Delta t_{0}$ and (iii) the implicit scheme at $20\Delta t_{0}$.}
\label{fig:tc10-q}
\end{figure}

The unsteady motion of the plate induces dynamic stall, which occurs when the motion drives the angle of attack above its static stall value \citep{carrProgressAnalysisPrediction1988}. As the plate pitching upward, the flow separates at the leading edge (\cref{fig:tc10-wz}(a)) and then develops into a large-scale dynamic stall vortex (\cref{fig:tc10-wz}(b)), with massive unsteady separation across the chord (\cref{fig:tc10-wz}(c,d)) \citep{carrProgressAnalysisPrediction1988,mccroskeyDynamicStallExperiments1976,visbalAnalysisDynamicStall2018}.
This phenomenon is associated with a delay in stall, and the resulting loss of lift, to higher angles of attack \citep{carrProgressAnalysisPrediction1988,visbalAnalysisDynamicStall2018}.
Therefore, to validate that this process is captured accurately, the $C_L$ obtained using the present explicit and implicit
schemes is compared to that of \citet{garmannNumericalInvestigationTransitional2011}, with $C_D$ additionally considered (\cref{fig:tc10-forces}). There is extremely
close agreement in the lift development for $t^{*}\lesssim2.0$, with the subsequent loss of lift occurring at essentially the same time
for both the explicit and implicit schemes and all timesteps considered, demonstrating that the implicit scheme accurately captures the dynamic stall process at increased timesteps (\cref{fig:tc10-forces}(a)).
Similarly, strong agreement is seen for $C_D$ in the period prior to the loss of lift (\cref{fig:tc10-forces}(b)).
The sole discrepancy during this period is the start-up transient ($t^{*}\approx0.25$), which \citet{garmannNumericalInvestigationTransitional2011} attribute to the inertial reaction of the fluid to the rotational acceleration of the plate, with the same transient occurring at the end of the motion ($t^{*}\approx3.79$).
The differences in these transients may be due to the compressibility effects and differences in underlying methods. The present work uses high-order spectral/hp with an incompressible formulation whereas \citet{garmannNumericalInvestigationTransitional2011} uses a high-order finite difference with a compressible formulation at a Mach number of $0.05$. These differences could also manifest themselves in the post-stall behaviour ($t^*\gtrsim3.0$) and in particular, affect the onset of transition after the dynamic stall vortex forms \citep{garmannNumericalInvestigationTransitional2011}. The transition is associated with the formation of rib vortices about the vortex (\cref{fig:tc10-q}(b)(i--iii)) that \citet{buchnerStabilityThreedimensionalEvolution2017} suggest arise from a centrifugal instability.
As transition is a stochastic process, better agreement would be expected between ensemble averages; however, \citet{garmannNumericalInvestigationTransitional2011} only report a single realisation of the motion. As the smaller-scale structures become more prominent during transition, these differences might also arise from the different modelling of eddy-energy dissipation in the implicit LES (i.e. no explicit subgrid model): spectral vanishing viscosity in our work and a high-order low-pass filter in \citet{garmannNumericalInvestigationTransitional2011}. The lift also becomes more sensitive to timestep size in the post-stall period, with the implicit scheme at $20\Delta t_{0}$ deviating from
both the explicit scheme at $\Delta t_{0}$ and the implicit scheme at $10\Delta t_{0}$ for $t^{*}\gtrsim3.0$, where high-amplitude oscillations also become apparent. By comparison,
$C_D$ is less sensitive to timestep size. Overall, the deviations in the forces, both between timesteps and from the reference data, arise in the period in which transition is expected to begin.

To investigate this further, isosurfaces of the Q-criterion are shown in \cref{fig:tc10-q} at $\alpha=40^{\circ}$ (hold), $20^{\circ}$ (pitching down) and $0^{\circ}$ (end), in rows (a)--(c), for the explicit scheme at $\Delta t_{0}$ and the implicit scheme at $10\Delta t_{0}$ and $20\Delta t_{0}$. 
The large-scale structures are captured at all timesteps, whereas the smaller structures that develop during transition differ between timesteps. As pointed out earlier, transition is a stochastic process and only a single realisation of the motion is given for each timestep, so differences in these smaller structures are expected.
At $\alpha=40^{\circ}$, which corresponds to the loss of lift, $C_L$ still agrees closely across all cases (\cref{fig:tc10-forces}(a)), and the leading-edge separation, the dynamic stall vortex and the vortices shed from the trailing edge agree closely for all timesteps (\cref{fig:tc10-q}(a)). 
The differences between timesteps become more prominent during the return motion, after the onset of transition (\cref{fig:tc10-q}(b,c)).
At $\alpha=20^{\circ}$ (\cref{fig:tc10-q}(b)), the dynamic stall vortex and the rib vortices arching over it agree closely across timesteps, whereas at the leading edge an early-stage dynamic stall vortex, which may correspond to the second co-rotating vortex observed by \citet{garmannNumericalInvestigationTransitional2011}, forms at $10\Delta t_{0}$ and $20\Delta t_{0}$ but not at $\Delta t_{0}$.
At $\alpha=0^{\circ}$ (\cref{fig:tc10-q}(c)), the organisation of the small-scale structures in the separated region over the aft half of the plate differs across all timesteps, with no consistent trend with timestep size, as may be expected of a transitional flow.

The computational efficiency of the implicit scheme for the pitching plate is assessed using the wall-clock speed-up, $S$ (\cref{eq:speedup}).
At $10\Delta t_{0}$ and $20\Delta t_{0}$ the implicit scheme runs $7.2$ and $13.3$ times faster than the explicit scheme at $\Delta t_{0}$, respectively.
Therefore, the implicit scheme can capture the dynamic stall process and the large-scale structures $13.3$ times faster than the explicit scheme, although the subsequent transition process is sensitive to increasing the timestep beyond $\Delta t_{0}$.

\section{Conclusions} \label{sec:conclusions}

In this work we have presented a linear-implicit velocity-correction scheme for the moving reference frame formulation of the incompressible Navier--Stokes equations, discretised using the high-order spectral/hp element method and implemented within the Nektar\texttt{++} framework. The solver has been extensively tested using several 2D and 3D benchmark problems, and its accuracy and performance have been thoroughly analysed. 

The results showed that the presented linear-implicit scheme behaves consistently in the limiting case of flows where advection is negligible (Stokes flow) and reproduces the outcome of the explicit scheme, in which the advection term is discretised explicitly in time.

The numerical tests demonstrated that the proposed method increases the stability and allows for larger timesteps. However, the amount of timestep increase is problem dependent. Denoting the largest allowable timestep in the explicit formulation as $\Delta t_0$, the linear-implicit scheme allows timesteps of $50\Delta t_0$ to $80\Delta t_0$ for translating objects with both constant and accelerating frame velocities (2D and 3D flow over a cylinder and plunging aerofoil). On the other hand, when the frame involves rotation, the timestep increase is capped by the restriction imposed by the explicit treatment of pseudoforce $\boldsymbol{\Omega}_0\times \mathbf{u}$. We demonstrated this will impose a restriction on timestep that is inversely proportional to the frame's angular velocity and the solution's polynomial order, i.e. $\Delta t \sim 1/(\Omega_0 \mathcal{P})$. Despite this restriction, the stable linear-implicit timestep was always an order of magnitude greater than that of the explicit scheme. The increase in $\Delta t$, however, now depends on the problem, the polynomial order and the frame's angular velocity, and varies from $10\Delta t_0$ to $20\Delta t_0$ (von K\'arm\'an pump, flow over a rotating cylinder and 3D pitching plate).

The increase in allowable timestep size leads to a simulation speed-up of about 10 to 14 times for translating bodies and 5 to 13 times for those involving rotation compared to the explicit scheme. This is also very much dependent on the problem at hand as discussed and demonstrated thoroughly in the results section. As a rule of thumb, when the timestep is the same for both linear-implicit and explicit schemes, the algorithm is slower than its explicit counterpart due to the computational overhead. However, once the timestep is increased, the saving in wall-clock time overcomes the computational overhead, and in general a speed-up of around 5 to 14 times than the explicit scheme is expected in practical problems.

It is worth stressing that not all of the allowable timestep increase can be exploited as it might affect the solution accuracy. For example, the 3D flow over a cylinder demonstrated that while the algorithm remains stable and gives fairly reasonable results until $50 \Delta t_0$, i.e. fifty times the explicit scheme timestep size, the results remain accurate up to $20 \Delta t_0$ where the mode B spanwise instability is captured. Nevertheless, this restriction is shared with any scheme and is not limited to the proposed algorithm where the physics dictates certain restrictions on the discretisation size. 

To summarise, the linear-implicit scheme provides an accurate solution algorithm for high-fidelity simulation of moving objects and allows large timestep size, well beyond its explicit counterpart. Thus, it is suitable for high-fidelity problems at industrial scales or for flows with moving bodies over a long physical time. The future directions for this work are further extending the algorithm to implicitly discretise the pseudoforce term without recoupling the momentum equations and further investigating the method in more industrially-relevant problems.

\section*{Data availability} Data will be made available on request.

\section*{Declaration of competing interest} The authors declare that they have
no known competing financial interests or personal relationships that could have
appeared to influence the work reported in this paper.

\section*{Funding} Harry Dunn acknowledges this work was supported by the Engineering and Physical
Sciences Research Council [grant number EP/W524700/1]. Henrik W\"ustenberg acknowledges this project received funding from the European Union's Horizon 2020 research and innovation programme under the Marie Sk\l{}odowska-Curie grant agreement No 955923.

\section*{Declaration of generative AI and AI-assisted technologies in the
manuscript preparation process} During the preparation of this work we
used Claude Opus 5.5 (Anthropic) to assist with English language check and in a few cases with sentence and paragraph structure. We also used this tool to generate Python scripts to aid with post-processing and data visualisation plots. The scripts uses the research data directly without any alteration or modification. We reviewed carefully any output from this tool and take full responsibility for the content of the published article.

\section*{Acknowledgements} This work used the ARCHER2 UK National
Supercomputing Service (\url{https://www.archer2.ac.uk}). The authors would like
to thank EPSRC for the computational time made available on the UK
supercomputing facility ARCHER/ARCHER2 via the UK Turbulence Consortium
(EP/X035484/1). This work also used the Cirrus NCR HPC Service at EPCC
(\url{http://www.cirrus.ac.uk}) funded by The University of Edinburgh, the
Edinburgh and South East Scotland City Region Deal, and UKRI, with computational
time also provided via the UK Turbulence Consortium.

\bibliographystyle{elsarticle-num-names}
\bibliography{references}

\end{document}